\documentclass[aps,prl,reprint,superscriptaddress,longbibliography,floatfix]{revtex4-2}
\usepackage{times}
\usepackage{amsmath,amssymb,amsthm,amsfonts,bm,braket,dcolumn,graphicx,mathrsfs,multirow,physics,xcolor,txfonts}
\usepackage{soul}
\usepackage[normalem]{ulem}
\usepackage[pdftex,colorlinks,linkcolor={red!75!black},citecolor={red!75!black},urlcolor={blue!75!black}]{hyperref}
\usepackage{comment}

\newcommand{\prlsec}[1]{\textcolor{red!75!black}{\emph{#1}}.---}
\renewcommand{\Re}{\operatorname{Re}}

\newcommand{\clr}{\color{red!75!black}}

\newcommand{\Var}{\operatorname{Var}}
\newcommand{\Cov}{\operatorname{Cov}}
\renewcommand{\Tr}{\operatorname{Tr}}
\newtheorem*{theorem}{Theorem}

\begin{document}

\title{No-Go Theorem on Strong-to-Weak Spontaneous Symmetry Breaking}

\author{Zi-Xi Fang}
\affiliation{School of Physics and Zhejiang Key Laboratory of Micro-nano Quantum Chips and Quantum Control, Zhejiang University, Hangzhou 310058, China}

\author{Chen Fang}
\email{cfang@iphy.ac.cn}
\affiliation{New Cornerstone Science Laboratory, Beijing National Laboratory for Condensed Matter Physics and Institute of Physics, Chinese Academy of Sciences, Beijing 100190, China}

\author{Kai Zhang}
\email{phykai@zju.edu.cn}
\affiliation{School of Physics and Zhejiang Key Laboratory of Micro-nano Quantum Chips and Quantum Control, Zhejiang University, Hangzhou 310058, China}

\date{\today}

\begin{abstract}
    Strong-to-weak spontaneous symmetry breaking (SW-SSB) manifests as nonlinear off-diagonal long-range order in mixed quantum states, which is diagnosed by fidelity correlations. 
    Directly evaluating these correlations in many-body systems requires exponential computational resources and remains challenging in experiments. 
    In this Letter, we establish a no-go theorem that upper-bounds SW-SSB order using the symmetry charge structure factor $S(\mathbf k)$. 
    As a result, SW-SSB order vanishes when the Brillouin-zone integral of $S(\mathbf k)^{-1}$ diverges. 
    In real space, this bound rules out SW-SSB in $d$ dimensions if the charge variance in subsystems of linear size $\ell$ grows more slowly than $(\ln\ell)^{2d}$. 
    For charge-conserving Liouvillian dynamics, we find that short-range Liouvillians forbid finite-time SW-SSB transitions in dimensions $d<3$ from charge-fluctuation-suppressed initial states. Moreover, long-range Liouvillians with power-law spatial decay can lower this critical dimension depending on the decay exponent.
\end{abstract}

\maketitle

\prlsec{Introduction}
Spontaneous symmetry breaking is central to the Landau paradigm of equilibrium phases of matter. It can be diagnosed by a local order parameter or by an off-diagonal long-range order, such as in Bose condensates and superconductors~\cite{CNYang1962,MW1966}. 
In open quantum systems, the interplay of unitary dynamics, decoherence, dissipation, and monitoring gives rise to intrinsic mixed-state phases of matter~\cite{Coser2019Quantum,Gorshkov2020PRL,Schuch2022Quantum,XuCK2023PRXQ,Fan2024PRXQ,Sang2024PRX,WangC2025PRX,Wang2025PRXQ,WangZhong2025PRB,BiZhen2025PRX,XQSun2025PRL,IKuo2024PRB,XueJia2025PRXQuantum,DongELiu2026PRB,SaBeri2025}. 
In particular, mixed states can exhibit a new form of symmetry breaking, called strong-to-weak spontaneous symmetry breaking (SW-SSB)~\cite{YouYZ2024PRB,Lessa2025,Weinstein2025PRL,ZhangPF2025CP,FengL2025PRL,Ippoliti2025PRL,WangZhong2025PRB,ShuoYang2025PRB,Ziereis2025arXiv,WangChong2026Review,JHZhang2024,IBloch2026,YZYou2026PRXQ,Carolyn2026arXiv,Haga2026arXiv,PFZhang2025PRB,Knap2025arXiv,MFisher2026arXiv,Chang2026arXiv,FangZhang2026,XuPan2026Fragmentation,Paviglianiti2026,Lucas2025PRB,AsafovMotrunich2026,LeeMoon2025Cluster}, where a strong symmetry~\cite{Prosen2012IOP,JiangL2014PRA} is spontaneously broken to its weak form. It manifests as nonlinear off-diagonal long-range order in the mixed state. Meanwhile, ordinary two-point correlations decay to zero at long distances, making SW-SSB unique to mixed states. 
This nonlinear order can be diagnosed by fidelity correlations~[Eq.~\eqref{eq:two_point_fidelity}], which are closely related to conditional mutual information~\cite{Hsieh2025PRL,Omar2015CMP,ChenGrover2026CMI}, or characterized by R\'enyi-$k$ correlations~\cite{JYLee2026arXiv,IBloch2026,YouYZ2024PRB,Weinstein2025PRL,ZhangPF2025CP,Sarma2026Dephased,AndoRyuWatanabe2026,Ding2026Ising}, whose spreading under open quantum dynamics~\footnote{The time evolution of R\'enyi-$k$ correlations under open quantum dynamics can sometimes be mapped onto imaginary-time evolution generated by an equilibrium Hamiltonian. This mapping relates the universal behavior of the spreading dynamics near criticality to that of classical statistical phase transitions.} has also been studied~\cite{MFisher2026arXiv,Chang2026arXiv,FangZhang2026}. 

In SW-SSB, off-diagonal long-range order emerges in the fidelity correlator of the strongly symmetric global state. Tracing out the complement of a subsystem A generally reduces the strong symmetry to a weak one, allowing for local fidelity order in the reduced density matrix $\rho_A$~[Eq.~\eqref{eq:local_bound_strong}]~\cite{Wang2026LocalSWSSB,LiuRZ2026arXiv,Carolyn2026arXiv}, which distinguishes SW-SSB from conventional SSB.
Physically, this local order reflects whether $\rho_A$ remains indistinguishable after inserting a local charge in the subsystem, as diagnosed by the one-point fidelity~\cite{LiuHo2026Metrology}. 
To understand this local order, consider the following two limiting cases. 
If every subsystem has a definite charge, inserting a local charge changes the subsystem charge and produces a state orthogonal to $\rho_A$. The resulting state is therefore distinguishable from $\rho_A$, ruling out SW-SSB order. 
In the maximally mixed state with fixed total charge, the subsystem exhibits a volume-law charge fluctuation~\cite{JYLee2026arXiv}. In this limiting case, one cannot distinguish whether a charge is inserted or not, allowing the local order to persist as the subsystem increases and SW-SSB survives. These two limits imply a deep connection between SW-SSB and symmetry charge fluctuations in space. 
Meanwhile, computing nonlinear SW-SSB correlations themselves costs resources growing exponentially with system size~\cite{Ippoliti2025PRL} and remains challenging to probe experimentally in generic interacting many-body systems~\cite{IBloch2026,Wei2026Processor}. 
The above considerations lead us to the following questions: How strongly must charge fluctuations be suppressed to rule out both local and global SW-SSB? Can we build a linear-correlation bound for nonlinear SW-SSB order? Inspired by the spirit of conventional SSB, is there a Mermin--Wagner-like theorem for mixed-state SW-SSB? 

These questions are resolved in this paper. 
We establish a no-go theorem [Eq.~\eqref{eq:no_go_theorem}] by bounding the spatially averaged local fidelity using the symmetry charge structure factor, which encode information about charge fluctuations in space. 
When charge fluctuations scale such that the upper bound vanishes as the subsystem size increases, both local and global SW-SSB are ruled out. 
Building on this theorem, we present two general applications. 
In Application I, we provide a charge-variance criterion for the absence of SW-SSB in a mixed state. If the charge variance for subsystems of linear size $\ell$ in spatial dimension $d$ grows more slowly than $(\ln\ell)^{2d}$, SW-SSB orders are ruled out. 
The second application addresses the following questions. 
If we begin with an initial state without SW-SSB order and evolve it under symmetry-preserving Liouvillian dynamics, can the system undergo a finite-time SW-SSB transition in $d$ dimensions? Under what conditions on the initial state and Liouvillian dynamics is such a transition allowed or forbidden?
We build a mixed-state analogue of the Mermin--Wagner theorem~\cite{MW1966,Hohenberg1967}. 
In $d<3$, a finite-time SW-SSB transition requires either long-range density fluctuations in the initial state, with the scaling given by our theorem, or a nonlocal Liouvillian that enables dissipation-driven charge scrambling. Our theorem further gives the corresponding critical exponents for Liouvillians in arbitrary dimensions, as illustrated in Table~\ref{tab:dyn-dimension}. 

\prlsec{No-go theorem on SW-SSB}
Consider a mixed state $\rho$ on a $d$-dimensional lattice with $L^d$ sites and finite local Hilbert-space dimension $d_{\text{loc}}\equiv \dim \mathcal{H}_i$. 
Suppose that $\rho$ is strongly symmetric under on-site symmetry $U$, $U\rho = e^{i\theta} \rho$, and let $O_i$ be a local charged operator satisfying $U O_i U^\dagger = e^{i\varphi} O_i$ with $e^{i\varphi}\neq 1$. 
The long-range SW-SSB can be diagnosed by the two-point fidelity correlator~\cite{Lessa2025}
\begin{equation}\label{eq:two_point_fidelity}
    \mathcal F_\rho(O_i O_j^\dagger)
    \equiv\bigl\|\sqrt\rho\,O_i O_j^\dagger\sqrt\rho\bigr\|_1,
\end{equation}
with $\|M\|_1\equiv\operatorname{Tr}\sqrt{M^\dagger M}$. 
For an on-site occupation basis $\{|q\rangle_i\}_{q=0}^{d_{\mathrm{loc}}-1}$, define the local occupation operator by $\hat n_i |q\rangle_i = q |q\rangle_i$ and the total charge by $\hat Q = \sum_i \hat n_i$. 
One choice of $O_i$ that lowers the charge at site $i$ by one is $O_i=\sum_{q=1}^{d_{\mathrm{loc}}-1}\sqrt q\,|q-1\rangle_i\langle q|$. It satisfies $O_i^\dagger O_i=\hat n_i$ and has operator norm $\|O_i\|_\infty=\sqrt{d_{\mathrm{loc}}-1}$. 

\begin{figure}[t]
    \centering
    \includegraphics[width=1\columnwidth]{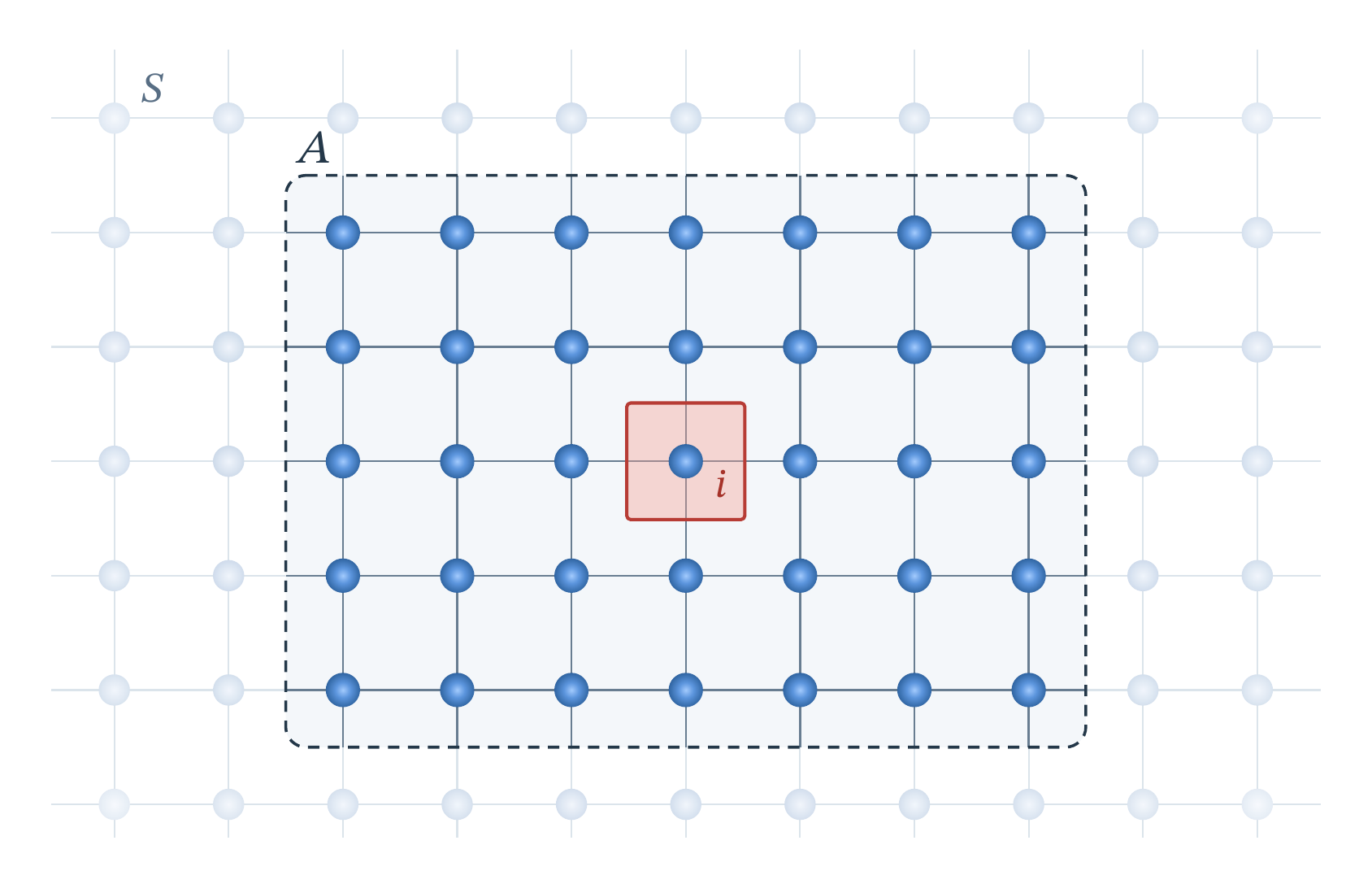}
    \caption{Subsystem geometry for the no-go theorem: a finite subregion $A$ (blue sites) inside the full lattice $S$ (gray sites), with a local charged operator $O_i$ acting at site $i\in A$ (red box).}
    \label{fig:1}
\end{figure}

Consider a subregion $A$ of the lattice, as illustrated in Fig.~\ref{fig:1}. In the thermodynamic limit, $A$ can grow arbitrarily large subject to $1 \ll |A| \ll L^d$. 
The corresponding reduced density matrix is $\rho_A = \Tr_{\bar{A}}\rho$. 
The global two-point fidelity and the local one-point fidelity obey the bound~\cite{Wang2026LocalSWSSB}
\begin{equation}\label{eq:local_bound_strong}
    \mathcal F_\rho(O_iO_j^{\dagger})\le\|O_j\|_\infty \mathcal{F}_{\rho_A}(O_i), \qquad i\in A,\quad j\notin A.
\end{equation}
Note that $\rho_A$ breaks strong symmetry down to weak symmetry, and can have support in several local charge sectors. 
The local fidelity is nonzero when $\rho_A$ and $O_i\rho_A O_i^\dagger$ have nonzero overlap. It signals local fidelity order if it remains nonzero as $|A|$ grows. 
In the following, we use the terms global and local SW-SSB order for order diagnosed by long-range two-point fidelity correlations and by a one-point fidelity, respectively. 
By the bound above, the absence of local SW-SSB order rules out global SW-SSB. 

Directly evaluating fidelity correlations are challenging for large regions $A$ because the cost of computing $\sqrt{\rho_A}$ generally grows exponentially with $|A|$. 
In this paper, our central finding is establishing a universal upper bound on the spatially averaged local fidelity, also on the global fidelity, using linear charge-density correlations. 
The no-go theorem on SW-SSB orders is stated as follows. 
\begin{theorem}
    For any mixed state $\rho$ and lattice subregion $A \subset \Lambda$, the site-averaged local fidelity $\overline{\mathcal{F}_{\rho_A}^2}\equiv|A|^{-1}\sum_{i\in A}\mathcal{F}_{\rho_A}^2(O_i)$ satisfies
    \begin{equation}\label{eq:no_go_theorem}
        \overline{\mathcal{F}_{\rho_A}^2} \le C_d \left[\int_{\mathrm{BZ}}\frac{d^dk}{(2\pi)^d\,s_A(\mathbf k)}\right]^{-1},
    \end{equation}
where $s_A(\mathbf k) = |A|^{-1}\sum_{x,y \in A}\Cov(n_x,n_{y})e^{i\mathbf k\cdot (y-x)}$ is the charge structure factor restricted to subsystem $A$, i.e., the equal-time density-density correlation function. Here, $\Cov(n_x,n_y) = \Tr[\rho\,\delta n_x\,\delta n_y]$ and $\delta n_x = n_x - \langle n_x\rangle$, with $\langle\cdot\rangle\equiv\Tr(\rho\,\cdot)$. The prefactor $C_d$ is a nonzero positive bounded constant that depends on the dimension of the local Hilbert space. 
\end{theorem}
From Eq.~\eqref{eq:no_go_theorem}, the upper bound is given by charge structure factor that characterizes density-density correlations in momentum space. 
If the integral diverges as $|A|\to\infty$, then the site-averaged local fidelity is enforced to zero, indicating the absence of both local and global SW-SSB orders. 
Ruling out SW-SSB via linear-correlation bound is therefore directly accessible in experiments without state tomography. 
The integral diverges when long-wavelength density fluctuations are sufficiently suppressed. 
For example, as discussed below, divergence occurs if the thermodynamic-limit structure factor scales as $|\textbf{k}|^{\alpha}$ near $\textbf{k}=0$ with exponent $\alpha\geq d$. 
Conversely, the boundedness of the integral is necessary but not sufficient for the presence of SW-SSB. 
Mathematically, the inverse-structure-factor form of Eq.~\eqref{eq:no_go_theorem} corresponds to the linear-prediction criterion for linear rigidity in stationary stochastic processes~\cite{BDQ2018}. 

\emph{Proof of the theorem}---
Here, we consider the U(1) symmetry, with local symmetry charge at site $i$ represented by $\hat n_i$. 
Thus, a charge fluctuation filed in space can be described as $\hat u_i = \hat n_i - \langle n_i\rangle$. 
Define the site-dependent phase twist operator $\hat W_{A,r} = \sum_{j,r+j \in A}{\hat u_{r+j} B_j} = \textbf{u}_r \cdot \textbf{B}$ in the subsystem $A$, with its $U(1)$ representation $e^{i\theta \hat W_{A,r}}$ and $\{B_j\}$ are real numbers. 
For a neat form, we temporarily ignore the $r$ index of $\hat W$ and bring it back when calculating the spatial average at the end. 
Here, the vector $\textbf{B}$ defined in space characterizes the response for the fluctuation-filed variation $\delta \textbf{u}$. 
Since $\hat O_i$ is the local charged operator, it carries nonzero symmetry charge and has the commutation relation 
\begin{equation}
    [\hat W_A, \hat O_i] = \chi O_i, \quad i\in A
\end{equation}
with $|\chi|=1$. 
Taking the fidelity-based expectation on both side of this commutation relation, it follows that $\langle [\hat W_A, \hat O_i]\rangle_{\mathcal{F}_{\rho_A}} = \langle \chi O_i \rangle_{\mathcal{F}_{\rho_A}}$, where $\langle \hat O \rangle_{\mathcal{F}_{\rho_A}} = \mathcal{F}_{\rho_A}(\hat O) \equiv \Vert \sqrt{\rho_A} \hat O \sqrt{\rho_A} \Vert_1$. 
It can be further expressed as 
\begin{equation}
    \begin{split}
        \chi \mathcal{F}_{\rho_A}(\hat O_i) &= \Vert \sqrt{\rho_A} (\hat W_A \hat O_i - \hat O_i \hat W_A ) \sqrt{\rho_A} \Vert_1 \\
        & \leq \Vert \sqrt{\rho_A} \hat W_A \hat O_i \sqrt{\rho_A} \Vert_1 + \Vert \sqrt{\rho_A} \hat O_i \hat W_A \sqrt{\rho_A} \Vert_1 \\
        & \leq \sqrt{\langle W_A^\dagger W_A\rangle_A} \left( \sqrt{\langle O_i O_i^\dagger\rangle_A} + \sqrt{\langle O_i^\dagger O_i\rangle_A} \right).
    \end{split}
\end{equation}
Here, the first inequality uses the triangle inequality for the trace norm, and the second inequality uses the standard Cauchy–Schwarz inequality for Hilbert–Schmidt operators. 
Finally, the factor $\left( \sqrt{\langle O_i O_i^\dagger\rangle_A} + \sqrt{\langle O_i^\dagger O_i\rangle_A} \right)$ in the last inequality is positive and bounded. 
For example, $O_i=c_i$ for a fermion annihilation operator, then it becomes $\sqrt{\langle (1-n_i)\rangle_A} + \sqrt{\langle n_i\rangle_A}$. 
Taking the norm square first and then taking the average over the subsystem for all $i\in A$, one can obtain the inequality bound for spatially-averaged local fidelity
\begin{equation}\label{eq:site_averaged_inequality}
    \overline{\mathcal{F}_{\rho_A}^2} \leq \frac{C_d}{|A|}\sum_r \langle W_{A,r}^\dagger W_{A,r} \rangle_A = \frac{C_d}{|A|}\sum_{r,i,j} B_{i-r} B_{j-r} \Cov(n_i, n_j)
\end{equation}
with $\Cov(n_i, n_j) = \langle u_i u_j\rangle$ and all spatial sums over subsystem $A$. 
Taking the Fourier transform for $B_r = \sum_{k} B(k) e^{-ikr}$ and defining $s_A(k)\equiv \frac{1}{|A|}\sum_{i,j\in A}e^{ik{j-i}}\Cov(n_i,n_j)$, Eq.~\eqref{eq:site_averaged_inequality} can be further written as
\begin{equation}
    \overline{\mathcal{F}_{\rho_A}^2} \leq C_d \int_{\mathrm{BZ}}\frac{d^dk}{(2\pi)^d}|B(\mathbf k)|^2s_A(\mathbf k),
\end{equation}
where $B(\mathbf k)$ is a normalized function $\int_{\mathrm{BZ}}\frac{d^dk}{(2\pi)^d}B(\mathbf k)=1$. 
We further optimize the inequality over normalized $\textbf{B}$ and obtain (see Appendix~\ref{app:thm-lemma})
\begin{equation*}
    \overline{\mathcal{F}_{\rho_A}^2} \leq C_d \inf_{p}\int_{\mathrm{BZ}}\frac{d^dk}{(2\pi)^d}|B(\mathbf k)|^2s_A(\mathbf k)=C_d \left[\int_{\mathrm{BZ}}\frac{d^dk}{(2\pi)^d s_A(\mathbf k)}\right]^{-1}.
\end{equation*}
This completes the proof of the theorem. 

\begin{figure}[!t]
    \centering
    \includegraphics[width=1\columnwidth]{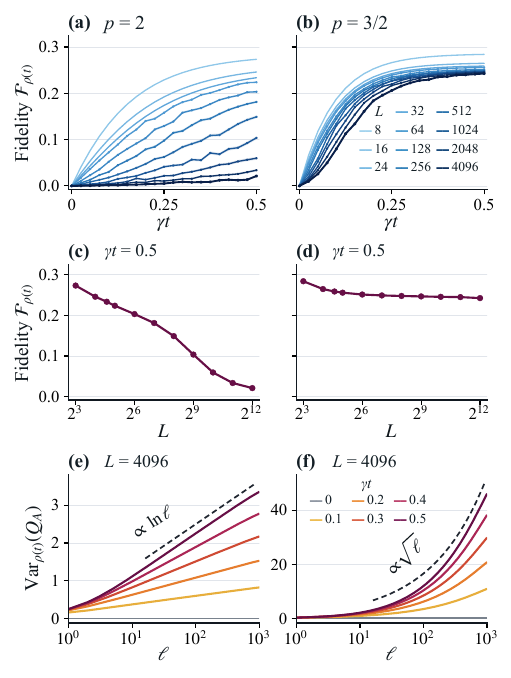}
    \caption{Numerical test on periodic chains initialized in $|1010\ldots\rangle$ under Eq.~\eqref{eq:ssep-lindblad} for $p=2$ (left column, $\beta=1=d$) and $p=3/2$ (right column, $\beta=1/2<d$). (a),(b)~Fidelity correlator $\mathcal{F}_{\rho(t)}\equiv\mathcal{F}_{\rho(t)}(O_{L/4}O_{3L/4}^\dagger)$ [Eq.~\eqref{eq:two_point_fidelity}] for $L=8\text{--}4096$: as $L$ increases, $\mathcal{F}_{\rho(t)}$ is suppressed toward zero across all $\gamma t\le0.5$ at $p=2$, whereas it develops finite-time order ($t_c<\infty$) and converges to a nonzero curve at $p=3/2$. (c),(d)~Finite-size scaling of $\mathcal{F}_{\rho(t)}$ versus $L$ at $\gamma t=0.5$, decaying toward zero at $p=2$ while saturating to a nonzero plateau at $p=3/2$. (e),(f)~Interval charge variance $\Var_{\rho(t)}(Q_A)$ versus interval length $\ell=|A|$ at $L=4096$: logarithmic scaling $\Var_{\rho(t)}(Q_A)\propto\ln\ell$ at $p=2$ stays within the $o(\ln^2\ell)$ no-go bound of Application~I, whereas algebraic scaling $\Var_{\rho(t)}(Q_A)\propto\sqrt{\ell}$ at $p=3/2$ lifts the bound for all $t>0$ (black dashed lines: $\ln\ell$ and $\sqrt{\ell}$ scaling).}
    \label{fig:2}
\end{figure}

\prlsec{Application I: A charge-variance criterion on the absence of SW-SSB}
Suppose that the subsystem $A$ has a definite symmetry charge, as in the product state $|+\rangle^{\otimes L}$ with $|+\rangle$ an eigenstate of the local symmetry charge. 
Inserting or removing one unit of charge in the subsystem produces a state orthogonal to the original reduced state, and the local fidelity therefore vanishes. 
At the other extreme, suppose that the charge variance of a subsystem $A$ obeys a volume law, i.e., $\Var(Q_A)\propto |A|$. 
For example, the charge variance scales linearly with the average subsystem charge $\nu |A|$, with $\nu$ denoting the average filling. In this case, the local fidelity could be nonzero, and SW-SSB is allowed. 
Between these two limiting cases, what scaling of the charge variance with the subsystem linear size $\ell$ is sufficient to rule out SW-SSB? 
Building on the theorem, we here establish a charge-variance criterion for the absence of both local and global SW-SSB. 
Specifically, the spatially averaged squared local fidelity is upper bounded by (see Appendix~\ref{app:window-variance})
\begin{equation}\label{eq:variance_bound}
    \overline{\mathcal{F}_{\rho_A}^2} \lesssim \frac{g(|A|)}{[\ln(\ell/2)]^{2d}},
\end{equation}
where $g(|A|)$ is a uniform upper bound on the charge variance in subregion $A$ and is non-decreasing with the subsystem size $|A|$. 
When the subsystem charge variance grows slower than $[\ln(\ell)]^{2d}$ in $d$ dimensions, $g(|A|)=o[(\ln\ell)^{2d}]$, thus $\overline{\mathcal{F}_{\rho_A}^2}\to 0$ as $\ell\to\infty$, and ruling out SW-SSB. 
Two numerical examples in 1D are shown in Fig.~\ref{fig:2}, where the first example in Figs.~\ref{fig:2}(a),(c),(e) exhibits $\Var(Q_A)\sim\ln\ell$ and SW-SSB is absent; whereas in the second example in Figs.~\ref{fig:2}(b),(d),(f), $\Var(Q_A)\sim \sqrt{\ell}$ and SW-SSB is present. 

The charge-variance criterion applies to equilibrium systems, for example, to subsystems of ground states with fixed total charge. 
In one dimension, the charge variance of a subsystem of length $\ell$ is bounded in gapped insulators~\cite{HurPRL2012}, $\Var(Q_\ell)=\mathcal{O}(1)$, and grows logarithmically in Luttinger liquids~\cite{HurPRB2010,GoldsteinSela2018}, $\Var(Q_\ell)\propto \ln \ell$. 
Both scalings satisfy the variance criterion in Eq.~\eqref{eq:variance_bound} and rule out both local and global SW-SSB. 
In the pure-state limit, the criterion rules out conventional SSB, aligning with the existing results. 
In $d\geq 2$, however, even area-law scaling~\cite{WilliamNC2022,Voinea2025CFL,Tam2024Corner}, $\Var(Q_\ell)\propto \ell^{d-1}$, exceeds the logarithmic threshold of the variance criterion in Eq.~\eqref{eq:variance_bound}, and thus allows the presence of SW-SSB. 
This criterion also applies to hyperuniform states of matter~\cite{Salvatore2018PhysReport,JeonSakai2026}, where different classes of uniformity in arbitrary dimensions exhibit various charge variance scalings.

\prlsec{Application II: The absence of finite-time SW-SSB transitions under Liouvillian dynamics}\label{sec:dynamics}
Consider an initial state evolving under the Lindblad master equation
\begin{equation}
    \frac{d\rho}{dt} = -i[H,\rho] + \sum_{\mu}L_\mu \rho L_{\mu}^\dagger -\frac{1}{2}\{L_\mu^\dagger L_\mu, \rho\} \equiv \mathcal{L}[\rho].
\end{equation}
We now apply our theorem to determine when a symmetric Lindbladian dynamics, with symmetry $Q$ and $[H,Q]=[L_\mu,Q]=0$ for all $\mu$, can drive a finite-time SW-SSB transition ($0<t_c<\infty$). 
Let's begin with an initial state $\rho_0$ whose inverse structure-factor integral in Eq.~\eqref{eq:no_go_theorem} diverges. By our theorem, such an initial state has no global and local SW-SSB orders. 
A finite-$t_c$ SW-SSB transition requires the initial mixed state to evolve into a state for which the inverse structure-factor integral becomes convergent as the subsystem size increases. 
If this integral remains divergent for all finite $t>0$, a finite-$t_c$ SW-SSB transition is ruled out under such Liouvillian dynamics. 
In what follows, we derive the conditions on the Liouvillian dynamics under which such a finite-time SW-SSB transition is allowed or forbidden in $d$ dimensions (see Table~\ref{tab:dyn-dimension} for a summary). 
It can thus be regarded as a mixed-state analogue of the Mermin--Wagner theorem in open quantum systems. 

Let $\langle O\rangle_t\equiv\operatorname{Tr}[\rho(t)O]$, and thus $\partial_t\langle O\rangle_t=\langle\mathcal L^\dagger[O]\rangle_t$. 
The adjoint Lindblad generator $\mathcal L^\dagger$ acting on operators gives
\begin{equation}\label{eq:dyn-product-rule}
    \mathcal L^\dagger(O^\dagger O)
    \!=\! \mathcal L^\dagger[O^\dagger] O
    \!+\! O^\dagger\mathcal L^\dagger[O]
    \!+\!\sum_\mu[L_\mu,O]^\dagger[L_\mu,O].
\end{equation}
We now apply it to the charge structure factor $S(\mathbf k,t)=\lim_{|A|\to\infty}s_A(\mathbf k,t)=\langle\delta n_{\mathbf k}^\dagger\delta n_{\mathbf k}\rangle_t$, where $n_{\mathbf k}\equiv|\Lambda|^{-1/2}\sum_{\mathbf x}e^{i\mathbf k\cdot\mathbf x}n_{\mathbf x}$ is the normalized density mode, $\delta n_{\mathbf k}\equiv n_{\mathbf k}-\langle n_{\mathbf k}\rangle_t$ is its fluctuation, and $|\Lambda|$ denotes the total number of lattice sites. 
This yields the equation of motion for $S(\mathbf k,t)$
\begin{equation}
    \partial_t S(\mathbf k,t)
    =2\Re\langle\delta n_{\mathbf k}^\dagger \mathcal L^\dagger[n_{\mathbf k}]\rangle_t
    + N(\mathbf k,t),
    \label{eq:dyn-window-exact}
\end{equation}
where $N(\mathbf k,t)\equiv\sum_\mu\langle[L_\mu,n_{\mathbf k}]^\dagger[L_\mu,n_{\mathbf k}]\rangle_t\ge0$ represents the dissipative noise contribution to the scrambling of structure factors. 

For systems with strong $U(1)$ symmetry, we assume that long-wavelength density fluctuations are governed by hydrodynamics~\cite{HanHartnoll2018,Caspar2016}.
Specifically, for small but nonzero wavevectors $\textbf{k}$, the time evolution of the density mode can be written as $\mathcal L^\dagger[n_{\mathbf k}]=-[\lambda(\mathbf k) + i\omega(\mathbf k)]n_{\mathbf k}+b_{\mathbf k}$, where $\lambda(\textbf{k})$ is its decay rate and tends to zero as $\textbf{k}\to 0$, $\omega(\mathbf k)$ is its oscillation frequency, and $b_{\mathbf k}$ is an additional drift term.
With this form, Eq.~\eqref{eq:dyn-window-exact} reduces to $\partial_t S(\mathbf k,t)=-2\lambda(\mathbf k)S(\mathbf k,t)+N(\mathbf k,t)$, and thus the time evolution of $S(\mathbf{k},t)$ has the explicit form $S(\mathbf k,t)=e^{-2\lambda(\mathbf k)t}S(\mathbf k,0)+\int_0^t d\tau\,e^{-2\lambda(\mathbf k)(t-\tau)}N(\mathbf k,\tau)$. 

\begin{table}[tb]
    \centering
    \caption{Finite-time SW-SSB criterion for fluctuation-suppressed initial states ($\alpha\ge d$) [Eq.~\eqref{eq:dyn-main-dimension}], for finite-range jumps and long-range charge transfers across distance $r=|\mathbf r|$ at rate $w(\mathbf r)\propto r^{-p}$ ($p>d$, $k=|\mathbf k|$): $\times$ denotes a divergent inverse-structure-factor integral (ruling out finite-$t_c$ SW-SSB), whereas $\checkmark$ denotes a convergent integral (permitting finite-$t_c$ SW-SSB).}
    \label{tab:dyn-dimension}
    \begin{ruledtabular}
        \begin{tabular}{lcccc}
            Jump process ($|x-y|^{-(d + \beta)}$) & $N(\mathbf k)$ & $d=1$ & $d=2$ & $d\ge3$ \\
            \hline
            Finite-range & $\propto k^2$ & $\times$ & $\times$ & $\checkmark$ \\
            $\beta > 2$ & $\propto k^2$ & $\times$ & $\times$ & $\checkmark$ \\
            $1 \leq \beta < 2$ & $\propto k^{\beta}$ & $\times$ & $\checkmark$ & $\checkmark$ \\
            $0 < \beta < 1$ & $\propto k^{\beta}$ & $\checkmark$ & $\checkmark$ & $\checkmark$ \\
        \end{tabular}
    \end{ruledtabular}
\end{table}

Since $\lambda(\mathbf{k}) \to 0$ as $\mathbf{k}\to0$, we obtain, for any fixed finite time $t$, the following leading-order expression in the long-wavelength limit
\begin{equation}\label{eq:dyn-main-finite}
    S(\mathbf k,t)\sim S(\mathbf k,0) + \int_0^t N(\mathbf k,\tau)\,d\tau. 
\end{equation}
Suppose that the charge fluctuations in the initial state are sufficiently suppressed that the inverse structure-factor integral of $S(\mathbf k,0)$ diverges, ruling out SW-SSB. 
Then, SW-SSB can emerge at a finite time $t$ only if the accumulated noise contribution $\int_0^t N(\mathbf k,\tau)\,d\tau$ dominates the initial contribution $S(\mathbf k,0)$ in the long-wavelength limit and makes the inverse structure-factor integral convergent near $\mathbf k=0$. 
Specifically, we consider the isotropic case in which $S(\mathbf k,0)\sim a|\mathbf k|^\alpha$, with $\alpha\geq d$ so that the integral diverges. 
We assume that the accumulated noise-driven structure factor fluctuation satisfies $\int_0^t N(\mathbf k,\tau)\,d\tau \sim C_t|\mathbf k|^\beta$. 
Then, the small momenta contribution to the inverse structure-factor integral in Eq.~\eqref{eq:no_go_theorem} at any fixed $t>0$ scales as
\begin{equation}
    \int_{|\mathbf k|<\varepsilon}\frac{d^dk}{(2\pi)^d\,S(\mathbf k,t)}\propto\int_0^\varepsilon k^{d-1-\min(\alpha,\beta)}\,dk.
    \label{eq:dyn-main-dimension}
\end{equation}
This integral diverges whenever $\min(\alpha,\beta)\ge d$ and converges only when $\beta<d$. 

For finite-range Lindblad jump operators, local charge conservation bounds the long-wavelength noise quadratically (Appendix~\ref{app:dyn-local-noise}),
\begin{equation}
    0\le N(\mathbf k,t)\le c|\mathbf k|^2,
    \label{eq:dyn-main-local}
\end{equation}
which enforces $\beta\ge 2$, so the integral remains divergent in $d=1,2$ at every finite time $t>0$. Finite-range charge-conserving dynamics therefore rules out any finite-$t_c$ SW-SSB transition in $d=1,2$ and permits it only in $d\ge3$. 

However, long-range jump processes exhibit richer behavior. 
For jump process $L_{ij}=\sqrt{w_p(j-i)}\,O_i^\dagger O_j$, whose rates decay algebraically with distance as $w_p(r)\sim r^{-(d+\beta)}$ ($\beta>0$, see Appendix~\ref{app:dyn-local-noise}), different power indexes yield distinct no-go criteria in different dimensions, as summarized in Table~\ref{tab:dyn-dimension}. 
Fast decays with $\beta>2$ still yield quadratic noise $N(\mathbf k,t)\propto|\mathbf k|^2$ and permit finite-$t_c$ SW-SSB only in $d\ge3$. 
Slower algebraic decays with $0<\beta<2$ instead produce $N(\mathbf k,t)\propto|\mathbf k|^\beta$, lifting the no-go bound in $d\ge2$ for $1\le\beta<2$ and in all $d\ge1$ for $0<\beta<1$. 

\prlsec{Numerical Verifications}We illustrate Applications~I and~II on a chain ($d=1$) with $n=1$ ($O_i=|0\rangle_i\langle 1|$), initialized in $|1010\ldots\rangle$ ($S(k,0)=0$) and evolved under Lindblad master equation,
\begin{equation}
    \partial_t\rho=\sum_{i\ne j}\Bigl(L_{ij}\rho L_{ij}^\dagger-\frac12\bigl\{L_{ij}^\dagger L_{ij},\rho\bigr\}\Bigr),
    \label{eq:ssep-lindblad}
\end{equation}
where $L_{ij}=\sqrt{w_p(j-i)}\,O_i^\dagger O_j$ transfers a charge from site $j$ to $i$ at rate $w_p(r)=\gamma/|r|^p$ ($1<p<3$). In the bulk, $\mathcal L^\dagger n_k=-\lambda_L(k)n_k$ closes Eq.~\eqref{eq:dyn-window-exact} with $\lambda_L(k)=\sum_{r\ne0}w_p(r)[1-\cos(kr)]\propto|k|^{p-1}$ as $k\to0$. Since $\sum_{r\ne0}w_p(r)<\infty$, odd-distance particle-hole correlations remain nonzero at finite $t$, giving $N(k,t)\propto|k|^{p-1}$ ($\beta=p-1$; Appendix~\ref{app:dyn-local-noise}) and $S(k,t)\propto|k|^{p-1}$ for $t>0$. 
Application~II thus forbids finite-time SW-SSB at $p=2$ ($\beta=1=d$), whereas $p=3/2$ ($\beta=1/2<d$) lifts the bound for all $t>0$; in real space [Eq.~\eqref{eq:window}], these structure factors imply interval charge variances $\Var_{\rho(t)}(Q_A)\propto\ln\ell$ versus $\ell^{2-p}=\sqrt{\ell}$ for $|A|=\ell$.

Fig.~\ref{fig:2} confirms both predictions on periodic chains up to $L=4096$. We evaluate the two-point fidelity correlator $\mathcal{F}_{\rho(t)}(O_x O_y^\dagger)$ [Eq.~\eqref{eq:two_point_fidelity}] between two sites, $x=L/4$ and $y=3L/4$, using trajectory-based conditional Monte Carlo sampling up to $L=4096$ ($512$ independent trajectory samples with $2^{15}$ conditional Monte Carlo sweeps per sample). For $p=2$, $\mathcal{F}_{\rho(t)}$ decays toward zero with increasing $L$ at all simulated times [Figs.~\ref{fig:2}(a),(c)], ruling out a finite-$t_c$ transition. For $p=3/2$, $\mathcal{F}_{\rho(t)}$ instead converges to a finite nonzero plateau as $L$ grows [Figs.~\ref{fig:2}(b),(d)], establishing finite-time SW-SSB order. Consistently, at $L=4096$, $\Var_{\rho(t)}(Q_A)$ grows only as $\ln\ell$ for $p=2$ [Fig.~\ref{fig:2}(e)], obeying the $o(\ln^2\ell)$ no-go bound of Application~I, whereas $p=3/2$ develops $\sqrt{\ell}$ scrambling for all $t>0$ [Fig.~\ref{fig:2}(f)], lifting the bound and enabling a finite-$t_c$ SW-SSB transition. 

\prlsec{Conclusion}
We have established a universal no-go theorem that bounds mixed-state SW-SSB order directly in terms of the linear density-density correlation. 
This theorem provides a criterion for determining whether charge fluctuations in space are sufficiently suppressed to rule out both local and global SW-SSB order. 
Building on this theorem, we provide a subsystem charge-variance criterion that excludes SW-SSB when the charge variance in a subsystem of linear size $\ell$ grows more slowly than $(\ln\ell)^{2d}$ in $d$ dimensions (Application I). 
We further apply the theorem on charge-conserving Liouvillian dynamics to establish a Mermin-Wagner theorem for SW-SSB. 
We find that if we begin with an initial state without SW-SSB, the emergence of a finite-time SW-SSB transition requires either an initial state with long-range density fluctuations that exceed the threshold established by the theorem or a nonlocal Liouvillian that enables dissipation-driven charge scrambling. 
Table.~\ref{tab:dyn-dimension} lists the power-law decay exponents of long-range Liouvillians in arbitrary spatial dimensions. 

Our no-go theorem for SW-SSB order is established in terms of the symmetry-charge structure factor and thus applies irrespective of how the state is prepared or which physical system is considered. By contrast, Ref.~\cite{WanJian2026} recently established that in fermionic systems, finite-strength density dephasing of any pure state rules out local fermion-odd SW-SSB in all dimensions. There, the Pauli exclusion principle plays a central role, showing how additional structure from fermionic statistics and specific decoherence channels can yield dimension-independent constraints.

We now comment on the advantages of our theorem and its potential extensions and applications. 
First, in some cases, the calculations required to diagnose SW-SSB can be greatly simplified. One extreme example is a maximally mixed state within a fixed charge sector, where the density matrix is diagonal in the occupation basis. However, ruling out SW-SSB is challenging for a generic many-body state with strong coherence between different occupation configurations (the off-diagonal elements of the density matrix).
In this situation, it becomes particularly useful to establish a sufficient criterion for the absence of both local and global SW-SSB. Our criterion involves only linear charge-density correlations, which are readily accessible in both numerical calculations and experiments~\cite{Hartke2020,Hung2011Density}.

Second, the theorem can be directly extended to systems with additional symmetry constraints. For example, we expect the extension to systems with dipole conservation and other higher-moment conservation laws~\cite{Knap2025arXiv,StahlLake2022} to be straightforward. We leave these extensions to future works. 

Third, given the relation we have established between SW-SSB and linear density fluctuations, the discussion of such phases of matter may not be limited to quantum phases of matter.
In some biophysical systems, the global system has a conserved particle number, and subsystems usually exhibit various forms of spatial density fluctuations, as in hyperuniform systems~\cite{Huang2021Algae}.
This direction and this relation deserve further exploration in both theory and biophysical experiments. 

\begin{acknowledgements}
	\emph{{\clr Acknowledgement}.---}
    K.Z. and Z.-X. F. acknowledge support by the start-up grant at Zhejiang University. 
    C. Fang is supported by the National Natural Science Foundation of China (Grant Nos. 12325404, 12547112, and 12188101), the National Key R\&D Program of China (Grant Nos. 2022YFA1403800 and 2023YFA1406704), and the Chinese Academy of Sciences Strategic Priority Research Program (B) (Grant No. XDB1720000).
\end{acknowledgements}

\appendix
\setcounter{secnumdepth}{2}

\section{Details for optimized upper bound in the theorem}
\label{app:thm-lemma}

We minimize $\int_{\mathrm{BZ}}\frac{d^dk}{(2\pi)^d}|B(\mathbf k)|^2 s_A(\mathbf k)$ subject to the normalization $\int_{\mathrm{BZ}}\frac{d^dk}{(2\pi)^d}B(\mathbf k)=1$. Defining $\delta n_{A,\mathbf k}\equiv|A|^{-1/2}\sum_{x\in A}e^{i\mathbf k\cdot x}\delta n_x$, one directly has $s_A(\mathbf k)=\Tr(\rho\,\delta n_{A,\mathbf k}^\dagger\delta n_{A,\mathbf k})\ge 0$.

Setting $f(\mathbf k)=B(\mathbf k)\sqrt{s_A(\mathbf k)}$ and $g(\mathbf k)=1/\sqrt{s_A(\mathbf k)}$, the Cauchy--Schwarz inequality $\bigl(\int|f|^2\bigr)\bigl(\int|g|^2\bigr)\ge\bigl|\int fg\bigr|^2$ over the Brillouin zone gives
\begin{align}
    &\left(\int_{\mathrm{BZ}}\frac{d^dk}{(2\pi)^d}|B(\mathbf k)|^2 s_A(\mathbf k)\right)
    \left(\int_{\mathrm{BZ}}\frac{d^dk}{(2\pi)^d}\frac{1}{s_A(\mathbf k)}\right) \nonumber\\
    &\quad\ge \left|\int_{\mathrm{BZ}}\frac{d^dk}{(2\pi)^d}\bigl[B(\mathbf k)\sqrt{s_A(\mathbf k)}\bigr]\frac{1}{\sqrt{s_A(\mathbf k)}}\right|^2 \nonumber\\
    &\quad= \left|\int_{\mathrm{BZ}}\frac{d^dk}{(2\pi)^d}B(\mathbf k)\right|^2 = 1,
    \label{eq:app-cs-chain}
\end{align}
where $\sqrt{s_A(\mathbf k)}$ cancels inside the integrand and the last step uses the normalization of $B(\mathbf k)$. Dividing both sides of Eq.~\eqref{eq:app-cs-chain} by $\int_{\mathrm{BZ}}\frac{d^dk}{(2\pi)^d\,s_A(\mathbf k)}$ yields
\begin{equation}
    \int_{\mathrm{BZ}}\frac{d^dk}{(2\pi)^d}|B(\mathbf k)|^2 s_A(\mathbf k)
    \ge \left[\int_{\mathrm{BZ}}\frac{d^dk}{(2\pi)^d\,s_A(\mathbf k)}\right]^{-1}.
    \label{eq:app-cs-bound}
\end{equation}
Equality holds when $B(\mathbf k)\sqrt{s_A(\mathbf k)}\propto 1/\sqrt{s_A(\mathbf k)}$, namely
\begin{equation}
    B(\mathbf k) \propto \frac{1}{s_A(\mathbf k)},
    \label{eq:app-bstar}
\end{equation}
which saturates Eq.~\eqref{eq:app-cs-bound} and establishes Eq.~\eqref{eq:no_go_theorem}.

\section{Charge-variance Bound in Application I}
\label{app:window-variance}

To derive Eq.~\eqref{eq:variance_bound} from Eq.~\eqref{eq:no_go_theorem}, we connect the inverse-structure-factor integral of $s_A(\mathbf k)$ to real-space charge variances inside a hypercubic region $A\subset\Lambda$ of side length $\ell$ ($|A|=\ell^d$). The strategy is to average the charge variance over rectangular subwindows of all sizes up to $\ell$. This size average smooths out momentum-space oscillations and bounds the infrared weight of $s_A(\mathbf k)$, which then constrains the inverse integral via the Cauchy--Schwarz inequality.

First, we express subwindow charge variances in terms of $s_A(\mathbf k)$. For side lengths $\mathbf u=(u_1,\ldots,u_d)\in\{1,\ldots,\ell\}^d$, let $R_{\mathbf u}=\prod_{a=1}^d\{0,\ldots,u_a-1\}$ denote a rectangular block. Shifting $R_{\mathbf u}$ by $\mathbf r\in\mathbb Z^d$ and intersecting with $A$ defines the subwindow $J_{\mathbf r,\mathbf u}\equiv(\mathbf r+R_{\mathbf u})\cap A$ with charge $Q_{\mathbf r,\mathbf u}\equiv\sum_{\mathbf x\in J_{\mathbf r,\mathbf u}}n_{\mathbf x}$. Setting $\delta n_{\mathbf x}\equiv 0$ outside $A$ allows us to write $\delta Q_{\mathbf r,\mathbf u}=\sum_{\mathbf m\in R_{\mathbf u}}\delta n_{\mathbf r+\mathbf m}$ for every shift $\mathbf r\in\mathbb Z^d$. Summing $\langle(\delta Q_{\mathbf r,\mathbf u})^2\rangle$ over $\mathbf r\in\mathbb Z^d$ and transforming to momentum space yields
\begin{equation}\label{eq:window}
    \frac{1}{|A|}\sum_{\mathbf r\in\mathbb Z^d}\Var(Q_{\mathbf r,\mathbf u})
    =\int_{\mathrm{BZ}}\frac{d^dk}{(2\pi)^d}|D_{\mathbf u}(\mathbf k)|^2 s_A(\mathbf k),
\end{equation}
where $D_{\mathbf u}(\mathbf k)=\prod_{a=1}^d D_{u_a}(k_a)$ and $D_u(k)=\sum_{m=0}^{u-1}e^{ikm}$ is the one-dimensional window form factor~\cite{TS2003}.

Second, we bound the left-hand side of Eq.~\eqref{eq:window} and average over all block sizes $\mathbf u\in\{1,\ldots,\ell\}^d$. Let $g(|A|)\ge\max_{J\subseteq A}\Var(Q_J)$ be a uniform upper bound on the charge variance of subregions inside $A$. Along each axis $a$, the intersection $J_{\mathbf r,\mathbf u}$ is nonempty for at most $\ell+u_a-1<2\ell$ shifts $r_a$, so at most $2^d\ell^d=2^d|A|$ shifts $\mathbf r\in\mathbb Z^d$ contribute to the sum in Eq.~\eqref{eq:window}. Each nonempty term is bounded by $g(|A|)$, which gives $|A|^{-1}\sum_{\mathbf r\in\mathbb Z^d}\Var(Q_{\mathbf r,\mathbf u})\le 2^d g(|A|)$ for every $\mathbf u$.

Averaging Eq.~\eqref{eq:window} uniformly over $u_a\in\{1,\ldots,\ell\}$ along each axis factorizes the kernel into one-dimensional averages. Using $|D_u(k)|^2=\sin^2(uk/2)/\sin^2(k/2)=[1-\cos(uk)]/[2\sin^2(k/2)]$, we obtain
\begin{equation}
    \frac{1}{\ell}\sum_{u=1}^{\ell}|D_u(k)|^2
    =\frac{1-\ell^{-1}\sum_{u=1}^{\ell}\cos(uk)}{2\sin^2(k/2)}.
    \label{eq:kernel}
\end{equation}
For $2\pi/\ell\le|k|\le\pi$, the cosine sum averages over at least one full period and remains bounded by $1/2$. Specifically, using $\sum_{u=1}^{\ell}\cos(uk)=\sin(\ell k/2)\cos[(\ell+1)k/2]/\sin(k/2)$ together with $\sin(|k|/2)\ge|k|/\pi$ gives $\bigl|\ell^{-1}\sum_{u=1}^{\ell}\cos(uk)\bigr|\le[\ell\sin(|k|/2)]^{-1}\le\pi/(\ell|k|)\le 1/2$. Since the denominator satisfies $2\sin^2(k/2)\le k^2/2$, Eq.~\eqref{eq:kernel} yields $\ell^{-1}\sum_{u=1}^{\ell}|D_u(k)|^2\ge (1-1/2)/(k^2/2)=k^{-2}$. Restricting the Brillouin-zone integral to the infrared sector $K_\ell=\{\mathbf k\in\mathrm{BZ}:2\pi/\ell\le|k_a|\le\pi\ \text{for all }a\}$ then gives
\begin{equation}\label{eq:budget}
    \int_{K_\ell}\frac{d^dk}{(2\pi)^d}\frac{s_A(\mathbf k)}{\prod_{a=1}^d k_a^2}\le 2^d g(|A|).
\end{equation}

Finally, we relate Eq.~\eqref{eq:budget} to the inverse-structure-factor integral in Eq.~\eqref{eq:no_go_theorem}. For $\ell>2$, factoring the integrand on $K_\ell$ as $\prod_{a=1}^d|k_a|^{-1}=\bigl[s_A(\mathbf k)^{1/2}\prod_{a=1}^d|k_a|^{-1}\bigr]\cdot s_A(\mathbf k)^{-1/2}$, applying the Cauchy--Schwarz inequality, and using Eq.~\eqref{eq:budget} gives
\begin{equation}\label{eq:app-var-cs}
    \left(\int_{K_\ell}\frac{d^dk}{(2\pi)^d\prod_{a=1}^d|k_a|}\right)^2
    \le 2^d g(|A|)\int_{\mathrm{BZ}}\frac{d^dk}{(2\pi)^d\,s_A(\mathbf k)}.
\end{equation}
Because $K_\ell$ is a product of $d$ intervals $[-\pi,-2\pi/\ell]\cup[2\pi/\ell,\pi]$, the integral on the left factorizes into $\bigl[2\int_{2\pi/\ell}^{\pi}\frac{dk}{2\pi k}\bigr]^d=[\pi^{-1}\ln(\ell/2)]^d$. Combining Eq.~\eqref{eq:app-var-cs} with Eq.~\eqref{eq:no_go_theorem} yields
\begin{equation}\label{eq:app-var-final}
    \overline{\mathcal{F}_{\rho_A}^2}\le (2\pi^2)^d C_d\frac{g(|A|)}{[\ln(\ell/2)]^{2d}},
\end{equation}
which establishes Eq.~\eqref{eq:variance_bound}.

\section{Derivations for dynamics of the structure factor in Application II}
\label{app:dyn-local-noise}

The Hamiltonian enters the drift term of Eq.~\eqref{eq:dyn-window-exact}; the spatial range of the dissipative jumps constrains the source. For a jump \(L_X\) supported on \(X\), charge conservation implies \([Q_X,L_X]=0\), where \(Q_X=\sum_{\mathbf x\in X}n_{\mathbf x}\). Choosing \(\mathbf x_0\in X\) therefore gives
\begin{equation}
    [n_{\mathbf k},L_X]=\frac1{\sqrt{|\Lambda_L|}}\sum_{\mathbf x\in X}\left(e^{i\mathbf k\cdot\mathbf x}-e^{i\mathbf k\cdot\mathbf x_0}\right)[n_{\mathbf x},L_X].
    \label{eq:dyn-local-commutator}
\end{equation}
The constant Fourier component cancels: a local transfer adds and removes the same charge. For bounded local charges and jump strengths, fixed range, and a bounded number of jump terms per site, the remaining phase difference is \(O(|\mathbf k|)\). Each squared commutator contributes \(O(|\mathbf k|^2/|\Lambda_L|)\), and summing the order \(|\Lambda_L|\) terms yields
\begin{equation}
    0\le N(\mathbf k,t)\le c|\mathbf k|^2.
    \label{eq:dyn-local-noise-bound}
\end{equation}
This source bound follows directly from the Lindblad identity and holds even when the drift does not close into a scalar equation. Vanishing jump activity can suppress the source further.

For the finite window, jumps wholly inside \(A\) have the same cancellation. Jumps crossing its boundary can change \(Q_A\). If \(\partial_R A\) is the boundary layer of interaction range \(R\), there are order \(|\partial_R A|\) such terms, each contributing at most order \(|A|^{-1}\). Consequently,
\begin{equation}
    0\le N_A(\mathbf k,t)
    \le c_1|\mathbf k|^2+c_2\frac{|\partial_R A|}{|A|}.
    \label{eq:dyn-window-noise-bound}
\end{equation}
The boundary term accounts for window zero-mode noise and vanishes as every side of the rectangular window grows.

Independent white currents on nearest-neighbor bonds provide a simple quadratic source. A current deposits opposite charges at its endpoints, so its Fourier amplitude contains \(1-e^{ik_a}\). For bond-current covariance \(2B\delta(t-t')\),
\begin{equation}
    N(\mathbf k)=4B\sum_{a=1}^d\sin^2(k_a/2)
    \sim B|\mathbf k|^2.
    \label{eq:dyn-bond-noise}
\end{equation}
The continuum form is the divergence of a white current field~\cite{DeLuca2024}. Within the isotropic scalar setting, the quadratic upper bound preserves an initially divergent inverse integral in \(d=1,2\); in \(d>2\), a nonzero quadratic source makes the infrared contribution finite.

Long-range transfers provide the linear source used in Table~\ref{tab:dyn-dimension}. For binary occupations, take symmetric exclusion jumps~\cite{Jin2022Resistors}
\begin{equation}
    L_{\mathbf x,\mathbf r}=\sqrt{w(\mathbf r)}\,
    c_{\mathbf x+\mathbf r}^{\dagger}c_{\mathbf x},
    \qquad w(\mathbf r)=w(-\mathbf r),
\end{equation}
where \(c_{\mathbf x}\) annihilates a fermion. Each jump conserves total charge. A successful transfer changes the normalized mode by an amount with squared magnitude \(2[1-\cos(\mathbf k\cdot\mathbf r)]/|\Lambda_L|\). The exact homogeneous source is
\begin{equation}
    N(\mathbf k,t)=\sum_{\mathbf r}w(\mathbf r)[1-\cos(\mathbf k\cdot\mathbf r)]\,\langle n_{\mathbf0}(1-n_{\mathbf r})\rangle_t.
    \label{eq:dyn-exclusion-noise}
\end{equation}
If \(w(\mathbf r)\sim w_0/|\mathbf r|^{d+1}\) and the distant jump activity tends to \(\nu(1-\nu)>0\), then \(N(\mathbf k,t)\propto|\mathbf k|\). 
Transfers shorter and longer than the wavelength contribute respectively as \(|\mathbf k|^2\int_1^{1/|\mathbf k|}dr\) and \(\int_{1/|\mathbf k|}^{\infty}dr/r^2\), both of order \(|\mathbf k|\). The unbounded jump range supplies the linear noise while allowing finite local dimension and exactly fixed total charge; related fractional hydrodynamic limits are studied in Ref.~\cite{Jara2009}.

\bibliography{refs_main.bib}

\begin{thebibliography}{76}%
\makeatletter
\providecommand \@ifxundefined [1]{%
 \@ifx{#1\undefined}
}%
\providecommand \@ifnum [1]{%
 \ifnum #1\expandafter \@firstoftwo
 \else \expandafter \@secondoftwo
 \fi
}%
\providecommand \@ifx [1]{%
 \ifx #1\expandafter \@firstoftwo
 \else \expandafter \@secondoftwo
 \fi
}%
\providecommand \natexlab [1]{#1}%
\providecommand \enquote  [1]{``#1''}%
\providecommand \bibnamefont  [1]{#1}%
\providecommand \bibfnamefont [1]{#1}%
\providecommand \citenamefont [1]{#1}%
\providecommand \href@noop [0]{\@secondoftwo}%
\providecommand \href [0]{\begingroup \@sanitize@url \@href}%
\providecommand \@href[1]{\@@startlink{#1}\@@href}%
\providecommand \@@href[1]{\endgroup#1\@@endlink}%
\providecommand \@sanitize@url [0]{\catcode `\\12\catcode `\$12\catcode
  `\&12\catcode `\#12\catcode `\^12\catcode `\_12\catcode `\%12\relax}%
\providecommand \@@startlink[1]{}%
\providecommand \@@endlink[0]{}%
\providecommand \url  [0]{\begingroup\@sanitize@url \@url }%
\providecommand \@url [1]{\endgroup\@href {#1}{\urlprefix }}%
\providecommand \urlprefix  [0]{URL }%
\providecommand \Eprint [0]{\href }%
\providecommand \doibase [0]{https://doi.org/}%
\providecommand \selectlanguage [0]{\@gobble}%
\providecommand \bibinfo  [0]{\@secondoftwo}%
\providecommand \bibfield  [0]{\@secondoftwo}%
\providecommand \translation [1]{[#1]}%
\providecommand \BibitemOpen [0]{}%
\providecommand \bibitemStop [0]{}%
\providecommand \bibitemNoStop [0]{.\EOS\space}%
\providecommand \EOS [0]{\spacefactor3000\relax}%
\providecommand \BibitemShut  [1]{\csname bibitem#1\endcsname}%
\let\auto@bib@innerbib\@empty
\bibitem [{\citenamefont {Yang}(1962)}]{CNYang1962}%
  \BibitemOpen
  \bibfield  {author} {\bibinfo {author} {\bibfnamefont {C.~N.}\ \bibnamefont
  {Yang}},\ }\bibfield  {title} {\bibinfo {title} {Concept of off-diagonal
  long-range order and the quantum phases of liquid {He} and of
  superconductors},\ }\href {https://doi.org/10.1103/RevModPhys.34.694}
  {\bibfield  {journal} {\bibinfo  {journal} {Rev. Mod. Phys.}\ }\textbf
  {\bibinfo {volume} {34}},\ \bibinfo {pages} {694} (\bibinfo {year}
  {1962})}\BibitemShut {NoStop}%
\bibitem [{\citenamefont {Mermin}\ and\ \citenamefont {Wagner}(1966)}]{MW1966}%
  \BibitemOpen
  \bibfield  {author} {\bibinfo {author} {\bibfnamefont {N.~D.}\ \bibnamefont
  {Mermin}}\ and\ \bibinfo {author} {\bibfnamefont {H.}~\bibnamefont
  {Wagner}},\ }\bibfield  {title} {\bibinfo {title} {Absence of ferromagnetism
  or antiferromagnetism in one- or two-dimensional isotropic {Heisenberg}
  models},\ }\href {https://doi.org/10.1103/PhysRevLett.17.1133} {\bibfield
  {journal} {\bibinfo  {journal} {Phys. Rev. Lett.}\ }\textbf {\bibinfo
  {volume} {17}},\ \bibinfo {pages} {1133} (\bibinfo {year}
  {1966})}\BibitemShut {NoStop}%
\bibitem [{\citenamefont {Coser}\ and\ \citenamefont
  {P{\'{e}}rez-Garc{\'{i}}a}(2019)}]{Coser2019Quantum}%
  \BibitemOpen
  \bibfield  {author} {\bibinfo {author} {\bibfnamefont {A.}~\bibnamefont
  {Coser}}\ and\ \bibinfo {author} {\bibfnamefont {D.}~\bibnamefont
  {P{\'{e}}rez-Garc{\'{i}}a}},\ }\bibfield  {title} {\bibinfo {title}
  {Classification of phases for mixed states via fast dissipative evolution},\
  }\href {https://doi.org/10.22331/q-2019-08-12-174} {\bibfield  {journal}
  {\bibinfo  {journal} {{Quantum}}\ }\textbf {\bibinfo {volume} {3}},\ \bibinfo
  {pages} {174} (\bibinfo {year} {2019})}\BibitemShut {NoStop}%
\bibitem [{\citenamefont {Lieu}\ \emph {et~al.}(2020)\citenamefont {Lieu},
  \citenamefont {Belyansky}, \citenamefont {Young}, \citenamefont {Lundgren},
  \citenamefont {Albert},\ and\ \citenamefont {Gorshkov}}]{Gorshkov2020PRL}%
  \BibitemOpen
  \bibfield  {author} {\bibinfo {author} {\bibfnamefont {S.}~\bibnamefont
  {Lieu}}, \bibinfo {author} {\bibfnamefont {R.}~\bibnamefont {Belyansky}},
  \bibinfo {author} {\bibfnamefont {J.~T.}\ \bibnamefont {Young}}, \bibinfo
  {author} {\bibfnamefont {R.}~\bibnamefont {Lundgren}}, \bibinfo {author}
  {\bibfnamefont {V.~V.}\ \bibnamefont {Albert}},\ and\ \bibinfo {author}
  {\bibfnamefont {A.~V.}\ \bibnamefont {Gorshkov}},\ }\bibfield  {title}
  {\bibinfo {title} {Symmetry breaking and error correction in open quantum
  systems},\ }\href {https://doi.org/10.1103/PhysRevLett.125.240405} {\bibfield
   {journal} {\bibinfo  {journal} {Phys. Rev. Lett.}\ }\textbf {\bibinfo
  {volume} {125}},\ \bibinfo {pages} {240405} (\bibinfo {year}
  {2020})}\BibitemShut {NoStop}%
\bibitem [{\citenamefont {de~Groot}\ \emph {et~al.}(2022)\citenamefont
  {de~Groot}, \citenamefont {Turzillo},\ and\ \citenamefont
  {Schuch}}]{Schuch2022Quantum}%
  \BibitemOpen
  \bibfield  {author} {\bibinfo {author} {\bibfnamefont {C.}~\bibnamefont
  {de~Groot}}, \bibinfo {author} {\bibfnamefont {A.}~\bibnamefont {Turzillo}},\
  and\ \bibinfo {author} {\bibfnamefont {N.}~\bibnamefont {Schuch}},\
  }\bibfield  {title} {\bibinfo {title} {Symmetry protected topological order
  in open quantum systems},\ }\href {https://doi.org/10.22331/q-2022-11-10-856}
  {\bibfield  {journal} {\bibinfo  {journal} {{Quantum}}\ }\textbf {\bibinfo
  {volume} {6}},\ \bibinfo {pages} {856} (\bibinfo {year} {2022})}\BibitemShut
  {NoStop}%
\bibitem [{\citenamefont {Lee}\ \emph {et~al.}(2023)\citenamefont {Lee},
  \citenamefont {Jian},\ and\ \citenamefont {Xu}}]{XuCK2023PRXQ}%
  \BibitemOpen
  \bibfield  {author} {\bibinfo {author} {\bibfnamefont {J.~Y.}\ \bibnamefont
  {Lee}}, \bibinfo {author} {\bibfnamefont {C.-M.}\ \bibnamefont {Jian}},\ and\
  \bibinfo {author} {\bibfnamefont {C.}~\bibnamefont {Xu}},\ }\bibfield
  {title} {\bibinfo {title} {Quantum criticality under decoherence or weak
  measurement},\ }\href {https://doi.org/10.1103/PRXQuantum.4.030317}
  {\bibfield  {journal} {\bibinfo  {journal} {PRX Quantum}\ }\textbf {\bibinfo
  {volume} {4}},\ \bibinfo {pages} {030317} (\bibinfo {year}
  {2023})}\BibitemShut {NoStop}%
\bibitem [{\citenamefont {Fan}\ \emph {et~al.}(2024)\citenamefont {Fan},
  \citenamefont {Bao}, \citenamefont {Altman},\ and\ \citenamefont
  {Vishwanath}}]{Fan2024PRXQ}%
  \BibitemOpen
  \bibfield  {author} {\bibinfo {author} {\bibfnamefont {R.}~\bibnamefont
  {Fan}}, \bibinfo {author} {\bibfnamefont {Y.}~\bibnamefont {Bao}}, \bibinfo
  {author} {\bibfnamefont {E.}~\bibnamefont {Altman}},\ and\ \bibinfo {author}
  {\bibfnamefont {A.}~\bibnamefont {Vishwanath}},\ }\bibfield  {title}
  {\bibinfo {title} {Diagnostics of mixed-state topological order and breakdown
  of quantum memory},\ }\href {https://doi.org/10.1103/PRXQuantum.5.020343}
  {\bibfield  {journal} {\bibinfo  {journal} {PRX Quantum}\ }\textbf {\bibinfo
  {volume} {5}},\ \bibinfo {pages} {020343} (\bibinfo {year}
  {2024})}\BibitemShut {NoStop}%
\bibitem [{\citenamefont {Sang}\ \emph {et~al.}(2024)\citenamefont {Sang},
  \citenamefont {Zou},\ and\ \citenamefont {Hsieh}}]{Sang2024PRX}%
  \BibitemOpen
  \bibfield  {author} {\bibinfo {author} {\bibfnamefont {S.}~\bibnamefont
  {Sang}}, \bibinfo {author} {\bibfnamefont {Y.}~\bibnamefont {Zou}},\ and\
  \bibinfo {author} {\bibfnamefont {T.~H.}\ \bibnamefont {Hsieh}},\ }\bibfield
  {title} {\bibinfo {title} {Mixed-state quantum phases: Renormalization and
  quantum error correction},\ }\href
  {https://doi.org/10.1103/PhysRevX.14.031044} {\bibfield  {journal} {\bibinfo
  {journal} {Phys. Rev. X}\ }\textbf {\bibinfo {volume} {14}},\ \bibinfo
  {pages} {031044} (\bibinfo {year} {2024})}\BibitemShut {NoStop}%
\bibitem [{\citenamefont {Ma}\ \emph {et~al.}(2025)\citenamefont {Ma},
  \citenamefont {Zhang}, \citenamefont {Bi}, \citenamefont {Cheng},\ and\
  \citenamefont {Wang}}]{WangC2025PRX}%
  \BibitemOpen
  \bibfield  {author} {\bibinfo {author} {\bibfnamefont {R.}~\bibnamefont
  {Ma}}, \bibinfo {author} {\bibfnamefont {J.-H.}\ \bibnamefont {Zhang}},
  \bibinfo {author} {\bibfnamefont {Z.}~\bibnamefont {Bi}}, \bibinfo {author}
  {\bibfnamefont {M.}~\bibnamefont {Cheng}},\ and\ \bibinfo {author}
  {\bibfnamefont {C.}~\bibnamefont {Wang}},\ }\bibfield  {title} {\bibinfo
  {title} {Topological phases with average symmetries: The decohered, the
  disordered, and the intrinsic},\ }\href
  {https://doi.org/10.1103/PhysRevX.15.021062} {\bibfield  {journal} {\bibinfo
  {journal} {Phys. Rev. X}\ }\textbf {\bibinfo {volume} {15}},\ \bibinfo
  {pages} {021062} (\bibinfo {year} {2025})}\BibitemShut {NoStop}%
\bibitem [{\citenamefont {Wang}\ \emph {et~al.}(2025)\citenamefont {Wang},
  \citenamefont {Wu},\ and\ \citenamefont {Wang}}]{Wang2025PRXQ}%
  \BibitemOpen
  \bibfield  {author} {\bibinfo {author} {\bibfnamefont {Z.}~\bibnamefont
  {Wang}}, \bibinfo {author} {\bibfnamefont {Z.}~\bibnamefont {Wu}},\ and\
  \bibinfo {author} {\bibfnamefont {Z.}~\bibnamefont {Wang}},\ }\bibfield
  {title} {\bibinfo {title} {Intrinsic mixed-state topological order},\ }\href
  {https://doi.org/10.1103/PRXQuantum.6.010314} {\bibfield  {journal} {\bibinfo
   {journal} {PRX Quantum}\ }\textbf {\bibinfo {volume} {6}},\ \bibinfo {pages}
  {010314} (\bibinfo {year} {2025})}\BibitemShut {NoStop}%
\bibitem [{\citenamefont {Gu}\ \emph {et~al.}(2025)\citenamefont {Gu},
  \citenamefont {Wang},\ and\ \citenamefont {Wang}}]{WangZhong2025PRB}%
  \BibitemOpen
  \bibfield  {author} {\bibinfo {author} {\bibfnamefont {D.}~\bibnamefont
  {Gu}}, \bibinfo {author} {\bibfnamefont {Z.}~\bibnamefont {Wang}},\ and\
  \bibinfo {author} {\bibfnamefont {Z.}~\bibnamefont {Wang}},\ }\bibfield
  {title} {\bibinfo {title} {Spontaneous symmetry breaking in open quantum
  systems: Strong, weak, and strong-to-weak},\ }\href
  {https://doi.org/10.1103/3g6d-gn7b} {\bibfield  {journal} {\bibinfo
  {journal} {Phys. Rev. B}\ }\textbf {\bibinfo {volume} {112}},\ \bibinfo
  {pages} {245123} (\bibinfo {year} {2025})}\BibitemShut {NoStop}%
\bibitem [{\citenamefont {Guo}\ \emph {et~al.}(2025{\natexlab{a}})\citenamefont
  {Guo}, \citenamefont {Zhang}, \citenamefont {Zhang}, \citenamefont {Yang},\
  and\ \citenamefont {Bi}}]{BiZhen2025PRX}%
  \BibitemOpen
  \bibfield  {author} {\bibinfo {author} {\bibfnamefont {Y.}~\bibnamefont
  {Guo}}, \bibinfo {author} {\bibfnamefont {J.-H.}\ \bibnamefont {Zhang}},
  \bibinfo {author} {\bibfnamefont {H.-R.}\ \bibnamefont {Zhang}}, \bibinfo
  {author} {\bibfnamefont {S.}~\bibnamefont {Yang}},\ and\ \bibinfo {author}
  {\bibfnamefont {Z.}~\bibnamefont {Bi}},\ }\bibfield  {title} {\bibinfo
  {title} {Locally purified density operators for symmetry-protected
  topological phases in mixed states},\ }\href
  {https://doi.org/10.1103/PhysRevX.15.021060} {\bibfield  {journal} {\bibinfo
  {journal} {Phys. Rev. X}\ }\textbf {\bibinfo {volume} {15}},\ \bibinfo
  {pages} {021060} (\bibinfo {year} {2025}{\natexlab{a}})}\BibitemShut
  {NoStop}%
\bibitem [{\citenamefont {Huang}\ \emph
  {et~al.}(2025{\natexlab{a}})\citenamefont {Huang}, \citenamefont {Diehl},\
  and\ \citenamefont {Sun}}]{XQSun2025PRL}%
  \BibitemOpen
  \bibfield  {author} {\bibinfo {author} {\bibfnamefont {Z.-M.}\ \bibnamefont
  {Huang}}, \bibinfo {author} {\bibfnamefont {S.}~\bibnamefont {Diehl}},\ and\
  \bibinfo {author} {\bibfnamefont {X.-Q.}\ \bibnamefont {Sun}},\ }\bibfield
  {title} {\bibinfo {title} {Topological response in open quantum systems with
  weak symmetries},\ }\href {https://doi.org/10.1103/qg2g-nz88} {\bibfield
  {journal} {\bibinfo  {journal} {Phys. Rev. Lett.}\ }\textbf {\bibinfo
  {volume} {135}},\ \bibinfo {pages} {213002} (\bibinfo {year}
  {2025}{\natexlab{a}})}\BibitemShut {NoStop}%
\bibitem [{\citenamefont {Kuno}\ \emph {et~al.}(2024)\citenamefont {Kuno},
  \citenamefont {Orito},\ and\ \citenamefont {Ichinose}}]{IKuo2024PRB}%
  \BibitemOpen
  \bibfield  {author} {\bibinfo {author} {\bibfnamefont {Y.}~\bibnamefont
  {Kuno}}, \bibinfo {author} {\bibfnamefont {T.}~\bibnamefont {Orito}},\ and\
  \bibinfo {author} {\bibfnamefont {I.}~\bibnamefont {Ichinose}},\ }\bibfield
  {title} {\bibinfo {title} {Strong-to-weak symmetry breaking states in
  stochastic dephasing stabilizer circuits},\ }\href
  {https://doi.org/10.1103/PhysRevB.110.094106} {\bibfield  {journal} {\bibinfo
   {journal} {Phys. Rev. B}\ }\textbf {\bibinfo {volume} {110}},\ \bibinfo
  {pages} {094106} (\bibinfo {year} {2024})}\BibitemShut {NoStop}%
\bibitem [{\citenamefont {Guo}\ \emph {et~al.}(2025{\natexlab{b}})\citenamefont
  {Guo}, \citenamefont {Yang},\ and\ \citenamefont
  {Yu}}]{XueJia2025PRXQuantum}%
  \BibitemOpen
  \bibfield  {author} {\bibinfo {author} {\bibfnamefont {Y.}~\bibnamefont
  {Guo}}, \bibinfo {author} {\bibfnamefont {S.}~\bibnamefont {Yang}},\ and\
  \bibinfo {author} {\bibfnamefont {X.-J.}\ \bibnamefont {Yu}},\ }\bibfield
  {title} {\bibinfo {title} {Quantum strong-to-weak spontaneous symmetry
  breaking in decohered one-dimensional critical states},\ }\href
  {https://doi.org/10.1103/4vs5-l54f} {\bibfield  {journal} {\bibinfo
  {journal} {PRX Quantum}\ }\textbf {\bibinfo {volume} {6}},\ \bibinfo {pages}
  {040311} (\bibinfo {year} {2025}{\natexlab{b}})}\BibitemShut {NoStop}%
\bibitem [{\citenamefont {Zhao}\ \emph {et~al.}(2026)\citenamefont {Zhao},
  \citenamefont {Rao},\ and\ \citenamefont {Liu}}]{DongELiu2026PRB}%
  \BibitemOpen
  \bibfield  {author} {\bibinfo {author} {\bibfnamefont {Y.}~\bibnamefont
  {Zhao}}, \bibinfo {author} {\bibfnamefont {L.}~\bibnamefont {Rao}},\ and\
  \bibinfo {author} {\bibfnamefont {D.~E.}\ \bibnamefont {Liu}},\ }\bibfield
  {title} {\bibinfo {title} {Noncommutative weak measurements: Entanglement,
  symmetry breaking, and the role of readout},\ }\href
  {https://doi.org/10.1103/q7hz-qcxz} {\bibfield  {journal} {\bibinfo
  {journal} {Phys. Rev. B}\ }\textbf {\bibinfo {volume} {113}},\ \bibinfo
  {pages} {174312} (\bibinfo {year} {2026})}\BibitemShut {NoStop}%
\bibitem [{\citenamefont {S{\'a}}\ and\ \citenamefont
  {B{\'e}ri}(2025)}]{SaBeri2025}%
  \BibitemOpen
  \bibfield  {author} {\bibinfo {author} {\bibfnamefont {L.}~\bibnamefont
  {S{\'a}}}\ and\ \bibinfo {author} {\bibfnamefont {B.}~\bibnamefont
  {B{\'e}ri}},\ }\bibfield  {title} {\bibinfo {title} {Exactly solvable
  dissipative dynamics and one-form strong-to-weak spontaneous symmetry
  breaking in interacting two-dimensional spin systems},\ }\href
  {https://doi.org/10.1103/1lzb-vp1w} {\bibfield  {journal} {\bibinfo
  {journal} {Phys. Rev. B}\ }\textbf {\bibinfo {volume} {112}},\ \bibinfo
  {pages} {144311} (\bibinfo {year} {2025})}\BibitemShut {NoStop}%
\bibitem [{\citenamefont {Sala}\ \emph {et~al.}(2024)\citenamefont {Sala},
  \citenamefont {Gopalakrishnan}, \citenamefont {Oshikawa},\ and\ \citenamefont
  {You}}]{YouYZ2024PRB}%
  \BibitemOpen
  \bibfield  {author} {\bibinfo {author} {\bibfnamefont {P.}~\bibnamefont
  {Sala}}, \bibinfo {author} {\bibfnamefont {S.}~\bibnamefont
  {Gopalakrishnan}}, \bibinfo {author} {\bibfnamefont {M.}~\bibnamefont
  {Oshikawa}},\ and\ \bibinfo {author} {\bibfnamefont {Y.}~\bibnamefont
  {You}},\ }\bibfield  {title} {\bibinfo {title} {Spontaneous strong symmetry
  breaking in open systems: Purification perspective},\ }\href
  {https://doi.org/10.1103/PhysRevB.110.155150} {\bibfield  {journal} {\bibinfo
   {journal} {Phys. Rev. B}\ }\textbf {\bibinfo {volume} {110}},\ \bibinfo
  {pages} {155150} (\bibinfo {year} {2024})}\BibitemShut {NoStop}%
\bibitem [{\citenamefont {Lessa}\ \emph {et~al.}(2025)\citenamefont {Lessa},
  \citenamefont {Ma}, \citenamefont {Zhang}, \citenamefont {Bi}, \citenamefont
  {Cheng},\ and\ \citenamefont {Wang}}]{Lessa2025}%
  \BibitemOpen
  \bibfield  {author} {\bibinfo {author} {\bibfnamefont {L.~A.}\ \bibnamefont
  {Lessa}}, \bibinfo {author} {\bibfnamefont {R.}~\bibnamefont {Ma}}, \bibinfo
  {author} {\bibfnamefont {J.-H.}\ \bibnamefont {Zhang}}, \bibinfo {author}
  {\bibfnamefont {Z.}~\bibnamefont {Bi}}, \bibinfo {author} {\bibfnamefont
  {M.}~\bibnamefont {Cheng}},\ and\ \bibinfo {author} {\bibfnamefont
  {C.}~\bibnamefont {Wang}},\ }\bibfield  {title} {\bibinfo {title}
  {Strong-to-weak spontaneous symmetry breaking in mixed quantum states},\
  }\href {https://doi.org/10.1103/PRXQuantum.6.010344} {\bibfield  {journal}
  {\bibinfo  {journal} {PRX Quantum}\ }\textbf {\bibinfo {volume} {6}},\
  \bibinfo {pages} {010344} (\bibinfo {year} {2025})}\BibitemShut {NoStop}%
\bibitem [{\citenamefont {Weinstein}(2025)}]{Weinstein2025PRL}%
  \BibitemOpen
  \bibfield  {author} {\bibinfo {author} {\bibfnamefont {Z.}~\bibnamefont
  {Weinstein}},\ }\bibfield  {title} {\bibinfo {title} {Efficient detection of
  strong-to-weak spontaneous symmetry breaking via the {R\'enyi}-1
  correlator},\ }\href {https://doi.org/10.1103/PhysRevLett.134.150405}
  {\bibfield  {journal} {\bibinfo  {journal} {Phys. Rev. Lett.}\ }\textbf
  {\bibinfo {volume} {134}},\ \bibinfo {pages} {150405} (\bibinfo {year}
  {2025})}\BibitemShut {NoStop}%
\bibitem [{\citenamefont {Liu}\ \emph {et~al.}(2025)\citenamefont {Liu},
  \citenamefont {Chen}, \citenamefont {Zhang}, \citenamefont {Zhou},\ and\
  \citenamefont {Zhang}}]{ZhangPF2025CP}%
  \BibitemOpen
  \bibfield  {author} {\bibinfo {author} {\bibfnamefont {Z.}~\bibnamefont
  {Liu}}, \bibinfo {author} {\bibfnamefont {L.}~\bibnamefont {Chen}}, \bibinfo
  {author} {\bibfnamefont {Y.}~\bibnamefont {Zhang}}, \bibinfo {author}
  {\bibfnamefont {S.}~\bibnamefont {Zhou}},\ and\ \bibinfo {author}
  {\bibfnamefont {P.}~\bibnamefont {Zhang}},\ }\bibfield  {title} {\bibinfo
  {title} {Diagnosing strong-to-weak symmetry breaking via {Wightman}
  correlators},\ }\href {https://doi.org/10.1038/s42005-025-02199-7} {\bibfield
   {journal} {\bibinfo  {journal} {Commun. Phys.}\ }\textbf {\bibinfo {volume}
  {8}},\ \bibinfo {pages} {274} (\bibinfo {year} {2025})}\BibitemShut {NoStop}%
\bibitem [{\citenamefont {Sun}\ \emph {et~al.}(2025)\citenamefont {Sun},
  \citenamefont {Zhang},\ and\ \citenamefont {Feng}}]{FengL2025PRL}%
  \BibitemOpen
  \bibfield  {author} {\bibinfo {author} {\bibfnamefont {N.}~\bibnamefont
  {Sun}}, \bibinfo {author} {\bibfnamefont {P.}~\bibnamefont {Zhang}},\ and\
  \bibinfo {author} {\bibfnamefont {L.}~\bibnamefont {Feng}},\ }\bibfield
  {title} {\bibinfo {title} {Scheme to detect the strong-to-weak symmetry
  breaking via randomized measurements},\ }\href
  {https://doi.org/10.1103/7p5x-7yqb} {\bibfield  {journal} {\bibinfo
  {journal} {Phys. Rev. Lett.}\ }\textbf {\bibinfo {volume} {135}},\ \bibinfo
  {pages} {090403} (\bibinfo {year} {2025})}\BibitemShut {NoStop}%
\bibitem [{\citenamefont {Feng}\ \emph {et~al.}(2025)\citenamefont {Feng},
  \citenamefont {Cheng},\ and\ \citenamefont {Ippoliti}}]{Ippoliti2025PRL}%
  \BibitemOpen
  \bibfield  {author} {\bibinfo {author} {\bibfnamefont {X.}~\bibnamefont
  {Feng}}, \bibinfo {author} {\bibfnamefont {Z.}~\bibnamefont {Cheng}},\ and\
  \bibinfo {author} {\bibfnamefont {M.}~\bibnamefont {Ippoliti}},\ }\bibfield
  {title} {\bibinfo {title} {Hardness of observing strong-to-weak symmetry
  breaking},\ }\href {https://doi.org/10.1103/1xzd-g9s5} {\bibfield  {journal}
  {\bibinfo  {journal} {Phys. Rev. Lett.}\ }\textbf {\bibinfo {volume} {135}},\
  \bibinfo {pages} {200402} (\bibinfo {year} {2025})}\BibitemShut {NoStop}%
\bibitem [{\citenamefont {Guo}\ and\ \citenamefont
  {Yang}(2025)}]{ShuoYang2025PRB}%
  \BibitemOpen
  \bibfield  {author} {\bibinfo {author} {\bibfnamefont {Y.}~\bibnamefont
  {Guo}}\ and\ \bibinfo {author} {\bibfnamefont {S.}~\bibnamefont {Yang}},\
  }\bibfield  {title} {\bibinfo {title} {Strong-to-weak spontaneous symmetry
  breaking meets average symmetry-protected topological order},\ }\href
  {https://doi.org/10.1103/PhysRevB.111.L201108} {\bibfield  {journal}
  {\bibinfo  {journal} {Phys. Rev. B}\ }\textbf {\bibinfo {volume} {111}},\
  \bibinfo {pages} {L201108} (\bibinfo {year} {2025})}\BibitemShut {NoStop}%
\bibitem [{\citenamefont {Ziereis}\ \emph {et~al.}(2025)\citenamefont
  {Ziereis}, \citenamefont {Moudgalya},\ and\ \citenamefont
  {Knap}}]{Ziereis2025arXiv}%
  \BibitemOpen
  \bibfield  {author} {\bibinfo {author} {\bibfnamefont {N.}~\bibnamefont
  {Ziereis}}, \bibinfo {author} {\bibfnamefont {S.}~\bibnamefont {Moudgalya}},\
  and\ \bibinfo {author} {\bibfnamefont {M.}~\bibnamefont {Knap}},\ }\href@noop
  {} {\bibinfo {title} {Strong-to-weak symmetry breaking phases in steady
  states of quantum operations}} (\bibinfo {year} {2025}),\ \Eprint
  {https://arxiv.org/abs/2509.09669} {arXiv:2509.09669} \BibitemShut {NoStop}%
\bibitem [{\citenamefont {Wang}(2026)}]{WangChong2026Review}%
  \BibitemOpen
  \bibfield  {author} {\bibinfo {author} {\bibfnamefont {C.}~\bibnamefont
  {Wang}},\ }\href@noop {} {\bibinfo {title} {Strong-to-weak spontaneous
  symmetry breaking}} (\bibinfo {year} {2026}),\ \Eprint
  {https://arxiv.org/abs/2606.02555} {arXiv:2606.02555} \BibitemShut {NoStop}%
\bibitem [{\citenamefont {Zhang}\ \emph {et~al.}(2024)\citenamefont {Zhang},
  \citenamefont {Xu},\ and\ \citenamefont {Xu}}]{JHZhang2024}%
  \BibitemOpen
  \bibfield  {author} {\bibinfo {author} {\bibfnamefont {J.-H.}\ \bibnamefont
  {Zhang}}, \bibinfo {author} {\bibfnamefont {C.}~\bibnamefont {Xu}},\ and\
  \bibinfo {author} {\bibfnamefont {Y.}~\bibnamefont {Xu}},\ }\href@noop {}
  {\bibinfo {title} {Fluctuation-dissipation theorem and information geometry
  in open quantum systems}} (\bibinfo {year} {2024}),\ \Eprint
  {https://arxiv.org/abs/2409.18944} {arXiv:2409.18944} \BibitemShut {NoStop}%
\bibitem [{\citenamefont {Wang}\ \emph {et~al.}(2026)\citenamefont {Wang},
  \citenamefont {Kiely}, \citenamefont {Tell}, \citenamefont {Obermeyer},
  \citenamefont {Barendregt}, \citenamefont {Bojović}, \citenamefont {Preiss},
  \citenamefont {Sarma}, \citenamefont {Franz}, \citenamefont {Fisher},
  \citenamefont {Xu},\ and\ \citenamefont {Bloch}}]{IBloch2026}%
  \BibitemOpen
  \bibfield  {author} {\bibinfo {author} {\bibfnamefont {S.}~\bibnamefont
  {Wang}}, \bibinfo {author} {\bibfnamefont {T.~G.}\ \bibnamefont {Kiely}},
  \bibinfo {author} {\bibfnamefont {D.}~\bibnamefont {Tell}}, \bibinfo {author}
  {\bibfnamefont {J.}~\bibnamefont {Obermeyer}}, \bibinfo {author}
  {\bibfnamefont {M.}~\bibnamefont {Barendregt}}, \bibinfo {author}
  {\bibfnamefont {P.}~\bibnamefont {Bojović}}, \bibinfo {author}
  {\bibfnamefont {P.~M.}\ \bibnamefont {Preiss}}, \bibinfo {author}
  {\bibfnamefont {A.}~\bibnamefont {Sarma}}, \bibinfo {author} {\bibfnamefont
  {T.}~\bibnamefont {Franz}}, \bibinfo {author} {\bibfnamefont {M.~P.~A.}\
  \bibnamefont {Fisher}}, \bibinfo {author} {\bibfnamefont {C.}~\bibnamefont
  {Xu}},\ and\ \bibinfo {author} {\bibfnamefont {I.}~\bibnamefont {Bloch}},\
  }\href@noop {} {\bibinfo {title} {Observation of strong-to-weak spontaneous
  symmetry breaking in a dephased {Fermi} gas}} (\bibinfo {year} {2026}),\
  \Eprint {https://arxiv.org/abs/2604.16137} {arXiv:2604.16137} \BibitemShut
  {NoStop}%
\bibitem [{\citenamefont {Lu}\ \emph {et~al.}(2026)\citenamefont {Lu},
  \citenamefont {Liu}, \citenamefont {Gopalakrishnan},\ and\ \citenamefont
  {You}}]{YZYou2026PRXQ}%
  \BibitemOpen
  \bibfield  {author} {\bibinfo {author} {\bibfnamefont {T.-C.}\ \bibnamefont
  {Lu}}, \bibinfo {author} {\bibfnamefont {Y.-J.}\ \bibnamefont {Liu}},
  \bibinfo {author} {\bibfnamefont {S.}~\bibnamefont {Gopalakrishnan}},\ and\
  \bibinfo {author} {\bibfnamefont {Y.}~\bibnamefont {You}},\ }\bibfield
  {title} {\bibinfo {title} {Holographic duality between bulk topological order
  and boundary mixed-state order},\ }\href {https://doi.org/10.1103/lrqp-pnl1}
  {\bibfield  {journal} {\bibinfo  {journal} {PRX Quantum}\ }\textbf {\bibinfo
  {volume} {7}},\ \bibinfo {pages} {033041} (\bibinfo {year}
  {2026})}\BibitemShut {NoStop}%
\bibitem [{\citenamefont {Zhang}(2026)}]{Carolyn2026arXiv}%
  \BibitemOpen
  \bibfield  {author} {\bibinfo {author} {\bibfnamefont {C.}~\bibnamefont
  {Zhang}},\ }\href@noop {} {\bibinfo {title} {Local diagnostics for
  strong-to-weak spontaneous symmetry breaking and non-equilibrium phase
  transitions}} (\bibinfo {year} {2026}),\ \Eprint
  {https://arxiv.org/abs/2605.29113} {arXiv:2605.29113} \BibitemShut {NoStop}%
\bibitem [{\citenamefont {Haga}\ \emph {et~al.}(2026)\citenamefont {Haga},
  \citenamefont {Kunimi},\ and\ \citenamefont {Nakagawa}}]{Haga2026arXiv}%
  \BibitemOpen
  \bibfield  {author} {\bibinfo {author} {\bibfnamefont {T.}~\bibnamefont
  {Haga}}, \bibinfo {author} {\bibfnamefont {M.}~\bibnamefont {Kunimi}},\ and\
  \bibinfo {author} {\bibfnamefont {M.}~\bibnamefont {Nakagawa}},\ }\href@noop
  {} {\bibinfo {title} {Discontinuous strong-to-weak symmetry breaking
  transition from thermal pure states}} (\bibinfo {year} {2026}),\ \Eprint
  {https://arxiv.org/abs/2606.15062} {arXiv:2606.15062} \BibitemShut {NoStop}%
\bibitem [{\citenamefont {Chen}\ \emph {et~al.}(2025)\citenamefont {Chen},
  \citenamefont {Sun},\ and\ \citenamefont {Zhang}}]{PFZhang2025PRB}%
  \BibitemOpen
  \bibfield  {author} {\bibinfo {author} {\bibfnamefont {L.}~\bibnamefont
  {Chen}}, \bibinfo {author} {\bibfnamefont {N.}~\bibnamefont {Sun}},\ and\
  \bibinfo {author} {\bibfnamefont {P.}~\bibnamefont {Zhang}},\ }\bibfield
  {title} {\bibinfo {title} {Strong-to-weak symmetry breaking and entanglement
  transitions},\ }\href {https://doi.org/10.1103/PhysRevB.111.L060304}
  {\bibfield  {journal} {\bibinfo  {journal} {Phys. Rev. B}\ }\textbf {\bibinfo
  {volume} {111}},\ \bibinfo {pages} {L060304} (\bibinfo {year}
  {2025})}\BibitemShut {NoStop}%
\bibitem [{\citenamefont {Zerba}\ \emph {et~al.}(2025)\citenamefont {Zerba},
  \citenamefont {Gopalakrishnan},\ and\ \citenamefont {Knap}}]{Knap2025arXiv}%
  \BibitemOpen
  \bibfield  {author} {\bibinfo {author} {\bibfnamefont {C.}~\bibnamefont
  {Zerba}}, \bibinfo {author} {\bibfnamefont {S.}~\bibnamefont
  {Gopalakrishnan}},\ and\ \bibinfo {author} {\bibfnamefont {M.}~\bibnamefont
  {Knap}},\ }\href@noop {} {\bibinfo {title} {Strong-to-weak symmetry breaking
  in monitored dipole conserving quantum circuits}} (\bibinfo {year} {2025}),\
  \Eprint {https://arxiv.org/abs/2512.14830} {arXiv:2512.14830} \BibitemShut
  {NoStop}%
\bibitem [{\citenamefont {Hauser}\ \emph {et~al.}(2026)\citenamefont {Hauser},
  \citenamefont {Su}, \citenamefont {Ha}, \citenamefont {Lloyd}, \citenamefont
  {Kiely}, \citenamefont {Vasseur}, \citenamefont {Gopalakrishnan},
  \citenamefont {Xu},\ and\ \citenamefont {Fisher}}]{MFisher2026arXiv}%
  \BibitemOpen
  \bibfield  {author} {\bibinfo {author} {\bibfnamefont {J.}~\bibnamefont
  {Hauser}}, \bibinfo {author} {\bibfnamefont {K.}~\bibnamefont {Su}}, \bibinfo
  {author} {\bibfnamefont {H.}~\bibnamefont {Ha}}, \bibinfo {author}
  {\bibfnamefont {J.}~\bibnamefont {Lloyd}}, \bibinfo {author} {\bibfnamefont
  {T.~G.}\ \bibnamefont {Kiely}}, \bibinfo {author} {\bibfnamefont
  {R.}~\bibnamefont {Vasseur}}, \bibinfo {author} {\bibfnamefont
  {S.}~\bibnamefont {Gopalakrishnan}}, \bibinfo {author} {\bibfnamefont
  {C.}~\bibnamefont {Xu}},\ and\ \bibinfo {author} {\bibfnamefont {M.~P.~A.}\
  \bibnamefont {Fisher}},\ }\href@noop {} {\bibinfo {title} {Strong-to-weak
  symmetry breaking in open quantum systems: From discrete particles to
  continuum hydrodynamics}} (\bibinfo {year} {2026}),\ \Eprint
  {https://arxiv.org/abs/2602.16045} {arXiv:2602.16045} \BibitemShut {NoStop}%
\bibitem [{\citenamefont {Shu}\ \emph {et~al.}(2026)\citenamefont {Shu},
  \citenamefont {Zhang}, \citenamefont {Luo}, \citenamefont {You},\ and\
  \citenamefont {Sun}}]{Chang2026arXiv}%
  \BibitemOpen
  \bibfield  {author} {\bibinfo {author} {\bibfnamefont {C.}~\bibnamefont
  {Shu}}, \bibinfo {author} {\bibfnamefont {K.}~\bibnamefont {Zhang}}, \bibinfo
  {author} {\bibfnamefont {Z.-X.}\ \bibnamefont {Luo}}, \bibinfo {author}
  {\bibfnamefont {Y.}~\bibnamefont {You}},\ and\ \bibinfo {author}
  {\bibfnamefont {K.}~\bibnamefont {Sun}},\ }\href@noop {} {\bibinfo {title}
  {Universal dynamical scaling of strong-to-weak spontaneous symmetry breaking
  in open quantum systems}} (\bibinfo {year} {2026}),\ \Eprint
  {https://arxiv.org/abs/2603.06363} {arXiv:2603.06363} \BibitemShut {NoStop}%
\bibitem [{\citenamefont {Fang}\ and\ \citenamefont
  {Zhang}(2026)}]{FangZhang2026}%
  \BibitemOpen
  \bibfield  {author} {\bibinfo {author} {\bibfnamefont {Z.-X.}\ \bibnamefont
  {Fang}}\ and\ \bibinfo {author} {\bibfnamefont {K.}~\bibnamefont {Zhang}},\
  }\href@noop {} {\bibinfo {title} {Algebraic relaxation of strong-to-weak
  symmetry-breaking order via charge-sector broadening}} (\bibinfo {year}
  {2026}),\ \Eprint {https://arxiv.org/abs/2610.00474} {arXiv:2610.00474}
  \BibitemShut {NoStop}%
\bibitem [{\citenamefont {Xu}\ \emph {et~al.}(2026)\citenamefont {Xu},
  \citenamefont {Lu}, \citenamefont {Li},\ and\ \citenamefont
  {Pan}}]{XuPan2026Fragmentation}%
  \BibitemOpen
  \bibfield  {author} {\bibinfo {author} {\bibfnamefont {M.}~\bibnamefont
  {Xu}}, \bibinfo {author} {\bibfnamefont {K.}~\bibnamefont {Lu}}, \bibinfo
  {author} {\bibfnamefont {D.}~\bibnamefont {Li}},\ and\ \bibinfo {author}
  {\bibfnamefont {L.}~\bibnamefont {Pan}},\ }\href@noop {} {\bibinfo {title}
  {Hilbert-space fragmentation selects channels of strong-to-weak spontaneous
  symmetry breaking}} (\bibinfo {year} {2026}),\ \Eprint
  {https://arxiv.org/abs/2609.26453} {arXiv:2609.26453} \BibitemShut {NoStop}%
\bibitem [{\citenamefont {Paviglianiti}(2026)}]{Paviglianiti2026}%
  \BibitemOpen
  \bibfield  {author} {\bibinfo {author} {\bibfnamefont {A.}~\bibnamefont
  {Paviglianiti}},\ }\href@noop {} {\bibinfo {title} {Strong-to-weak
  spontaneous symmetry breaking in monitored {Clifford} matchgate circuits}}
  (\bibinfo {year} {2026}),\ \Eprint {https://arxiv.org/abs/2612.17818}
  {arXiv:2612.17818} \BibitemShut {NoStop}%
\bibitem [{\citenamefont {Huang}\ \emph
  {et~al.}(2025{\natexlab{b}})\citenamefont {Huang}, \citenamefont {Qi},
  \citenamefont {Zhang},\ and\ \citenamefont {Lucas}}]{Lucas2025PRB}%
  \BibitemOpen
  \bibfield  {author} {\bibinfo {author} {\bibfnamefont {X.}~\bibnamefont
  {Huang}}, \bibinfo {author} {\bibfnamefont {M.}~\bibnamefont {Qi}}, \bibinfo
  {author} {\bibfnamefont {J.-H.}\ \bibnamefont {Zhang}},\ and\ \bibinfo
  {author} {\bibfnamefont {A.}~\bibnamefont {Lucas}},\ }\bibfield  {title}
  {\bibinfo {title} {Hydrodynamics as the effective field theory of
  strong-to-weak spontaneous symmetry breaking},\ }\href
  {https://doi.org/10.1103/PhysRevB.111.125147} {\bibfield  {journal} {\bibinfo
   {journal} {Phys. Rev. B}\ }\textbf {\bibinfo {volume} {111}},\ \bibinfo
  {pages} {125147} (\bibinfo {year} {2025}{\natexlab{b}})}\BibitemShut
  {NoStop}%
\bibitem [{\citenamefont {Asafov}\ and\ \citenamefont
  {Motrunich}(2026)}]{AsafovMotrunich2026}%
  \BibitemOpen
  \bibfield  {author} {\bibinfo {author} {\bibfnamefont {D.}~\bibnamefont
  {Asafov}}\ and\ \bibinfo {author} {\bibfnamefont {O.~I.}\ \bibnamefont
  {Motrunich}},\ }\href@noop {} {\bibinfo {title} {Diffusive hydrodynamics in
  noisy quantum systems from strong-to-weak spontaneous symmetry breaking:
  Approach from microscopic path integral}} (\bibinfo {year} {2026}),\ \Eprint
  {https://arxiv.org/abs/2612.15796} {arXiv:2612.15796} \BibitemShut {NoStop}%
\bibitem [{\citenamefont {Lee}\ and\ \citenamefont
  {Moon}(2025)}]{LeeMoon2025Cluster}%
  \BibitemOpen
  \bibfield  {author} {\bibinfo {author} {\bibfnamefont {S.}~\bibnamefont
  {Lee}}\ and\ \bibinfo {author} {\bibfnamefont {E.-G.}\ \bibnamefont {Moon}},\
  }\bibfield  {title} {\bibinfo {title} {Robust mixed-state cluster states and
  spurious topological entanglement negativity},\ }\href
  {https://doi.org/10.1103/g9bs-s562} {\bibfield  {journal} {\bibinfo
  {journal} {Phys. Rev. B}\ }\textbf {\bibinfo {volume} {112}},\ \bibinfo
  {pages} {L161121} (\bibinfo {year} {2025})}\BibitemShut {NoStop}%
\bibitem [{\citenamefont {Buča}\ and\ \citenamefont
  {Prosen}(2012)}]{Prosen2012IOP}%
  \BibitemOpen
  \bibfield  {author} {\bibinfo {author} {\bibfnamefont {B.}~\bibnamefont
  {Buča}}\ and\ \bibinfo {author} {\bibfnamefont {T.}~\bibnamefont {Prosen}},\
  }\bibfield  {title} {\bibinfo {title} {A note on symmetry reductions of the
  {Lindblad} equation: transport in constrained open spin chains},\ }\href
  {https://doi.org/10.1088/1367-2630/14/7/073007} {\bibfield  {journal}
  {\bibinfo  {journal} {New J. Phys.}\ }\textbf {\bibinfo {volume} {14}},\
  \bibinfo {pages} {073007} (\bibinfo {year} {2012})}\BibitemShut {NoStop}%
\bibitem [{\citenamefont {Albert}\ and\ \citenamefont
  {Jiang}(2014)}]{JiangL2014PRA}%
  \BibitemOpen
  \bibfield  {author} {\bibinfo {author} {\bibfnamefont {V.~V.}\ \bibnamefont
  {Albert}}\ and\ \bibinfo {author} {\bibfnamefont {L.}~\bibnamefont {Jiang}},\
  }\bibfield  {title} {\bibinfo {title} {Symmetries and conserved quantities in
  {Lindblad} master equations},\ }\href
  {https://doi.org/10.1103/PhysRevA.89.022118} {\bibfield  {journal} {\bibinfo
  {journal} {Phys. Rev. A}\ }\textbf {\bibinfo {volume} {89}},\ \bibinfo
  {pages} {022118} (\bibinfo {year} {2014})}\BibitemShut {NoStop}%
\bibitem [{\citenamefont {Sang}\ and\ \citenamefont
  {Hsieh}(2025)}]{Hsieh2025PRL}%
  \BibitemOpen
  \bibfield  {author} {\bibinfo {author} {\bibfnamefont {S.}~\bibnamefont
  {Sang}}\ and\ \bibinfo {author} {\bibfnamefont {T.~H.}\ \bibnamefont
  {Hsieh}},\ }\bibfield  {title} {\bibinfo {title} {Stability of mixed-state
  quantum phases via finite {Markov} length},\ }\href
  {https://doi.org/10.1103/PhysRevLett.134.070403} {\bibfield  {journal}
  {\bibinfo  {journal} {Phys. Rev. Lett.}\ }\textbf {\bibinfo {volume} {134}},\
  \bibinfo {pages} {070403} (\bibinfo {year} {2025})}\BibitemShut {NoStop}%
\bibitem [{\citenamefont {Fawzi}\ and\ \citenamefont
  {Renner}(2015)}]{Omar2015CMP}%
  \BibitemOpen
  \bibfield  {author} {\bibinfo {author} {\bibfnamefont {O.}~\bibnamefont
  {Fawzi}}\ and\ \bibinfo {author} {\bibfnamefont {R.}~\bibnamefont {Renner}},\
  }\bibfield  {title} {\bibinfo {title} {Quantum conditional mutual information
  and approximate {Markov} chains},\ }\href
  {https://doi.org/10.1007/s00220-015-2466-x} {\bibfield  {journal} {\bibinfo
  {journal} {Commun. Math. Phys.}\ }\textbf {\bibinfo {volume} {340}},\
  \bibinfo {pages} {575} (\bibinfo {year} {2015})}\BibitemShut {NoStop}%
\bibitem [{\citenamefont {Chen}\ and\ \citenamefont
  {Grover}(2026)}]{ChenGrover2026CMI}%
  \BibitemOpen
  \bibfield  {author} {\bibinfo {author} {\bibfnamefont {Y.-H.}\ \bibnamefont
  {Chen}}\ and\ \bibinfo {author} {\bibfnamefont {T.}~\bibnamefont {Grover}},\
  }\href@noop {} {\bibinfo {title} {Nonperturbative constraints on stability
  and renormalization group flows in nonequilibrium matter}} (\bibinfo {year}
  {2026}),\ \Eprint {https://arxiv.org/abs/2602.04961} {arXiv:2602.04961}
  \BibitemShut {NoStop}%
\bibitem [{\citenamefont {Lee}(2026)}]{JYLee2026arXiv}%
  \BibitemOpen
  \bibfield  {author} {\bibinfo {author} {\bibfnamefont {J.~Y.}\ \bibnamefont
  {Lee}},\ }\href@noop {} {\bibinfo {title} {Charge scrambling in
  strong-to-weak spontaneous symmetry breaking}} (\bibinfo {year} {2026}),\
  \Eprint {https://arxiv.org/abs/2605.05288} {arXiv:2605.05288} \BibitemShut
  {NoStop}%
\bibitem [{\citenamefont {Sarma}(2026)}]{Sarma2026Dephased}%
  \BibitemOpen
  \bibfield  {author} {\bibinfo {author} {\bibfnamefont {A.}~\bibnamefont
  {Sarma}},\ }\href@noop {} {\bibinfo {title} {Strong-to-weak spontaneous
  symmetry breaking of dephased fermions}} (\bibinfo {year} {2026}),\ \Eprint
  {https://arxiv.org/abs/2609.37965} {arXiv:2609.37965} \BibitemShut {NoStop}%
\bibitem [{\citenamefont {Ando}\ \emph {et~al.}(2026)\citenamefont {Ando},
  \citenamefont {Ryu},\ and\ \citenamefont {Watanabe}}]{AndoRyuWatanabe2026}%
  \BibitemOpen
  \bibfield  {author} {\bibinfo {author} {\bibfnamefont {T.}~\bibnamefont
  {Ando}}, \bibinfo {author} {\bibfnamefont {S.}~\bibnamefont {Ryu}},\ and\
  \bibinfo {author} {\bibfnamefont {M.}~\bibnamefont {Watanabe}},\ }\bibfield
  {title} {\bibinfo {title} {Gauge theory and mixed state criticality},\ }\href
  {https://doi.org/10.1103/42dq-5xlf} {\bibfield  {journal} {\bibinfo
  {journal} {Phys. Rev. B}\ }\textbf {\bibinfo {volume} {113}},\ \bibinfo
  {pages} {115106} (\bibinfo {year} {2026})}\BibitemShut {NoStop}%
\bibitem [{\citenamefont {Ding}\ \emph {et~al.}(2026)\citenamefont {Ding},
  \citenamefont {Guo}, \citenamefont {Bi},\ and\ \citenamefont
  {Yan}}]{Ding2026Ising}%
  \BibitemOpen
  \bibfield  {author} {\bibinfo {author} {\bibfnamefont {Y.-M.}\ \bibnamefont
  {Ding}}, \bibinfo {author} {\bibfnamefont {Y.}~\bibnamefont {Guo}}, \bibinfo
  {author} {\bibfnamefont {Z.}~\bibnamefont {Bi}},\ and\ \bibinfo {author}
  {\bibfnamefont {Z.}~\bibnamefont {Yan}},\ }\bibfield  {title} {\bibinfo
  {title} {Strong-to-weak spontaneous symmetry breaking in a
  {$(2+1)$}-dimensional transverse-field {Ising} model under decoherence},\
  }\href {https://doi.org/10.1103/6jd7-8zlr} {\bibfield  {journal} {\bibinfo
  {journal} {Phys. Rev. B}\ }\textbf {\bibinfo {volume} {114}},\ \bibinfo
  {pages} {355123} (\bibinfo {year} {2026})}\BibitemShut {NoStop}%
\bibitem [{Note1()}]{Note1}%
  \BibitemOpen
  \bibinfo {note} {The time evolution of R\'enyi-$k$ correlations under open
  quantum dynamics can sometimes be mapped onto imaginary-time evolution
  generated by an equilibrium Hamiltonian. This mapping relates the universal
  behavior of the spreading dynamics near criticality to that of classical
  statistical phase transitions.}\BibitemShut {Stop}%
\bibitem [{\citenamefont {Divi}\ \emph {et~al.}(2026)\citenamefont {Divi},
  \citenamefont {Lessa},\ and\ \citenamefont {Wang}}]{Wang2026LocalSWSSB}%
  \BibitemOpen
  \bibfield  {author} {\bibinfo {author} {\bibfnamefont {F.}~\bibnamefont
  {Divi}}, \bibinfo {author} {\bibfnamefont {L.~A.}\ \bibnamefont {Lessa}},\
  and\ \bibinfo {author} {\bibfnamefont {C.}~\bibnamefont {Wang}},\ }\href@noop
  {} {\bibinfo {title} {Local strong-to-weak spontaneous symmetry breaking}}
  (\bibinfo {year} {2026}),\ \Eprint {https://arxiv.org/abs/2605.28967}
  {arXiv:2605.28967} \BibitemShut {NoStop}%
\bibitem [{\citenamefont {Liu}\ \emph {et~al.}(2026)\citenamefont {Liu},
  \citenamefont {Yi},\ and\ \citenamefont {Else}}]{LiuRZ2026arXiv}%
  \BibitemOpen
  \bibfield  {author} {\bibinfo {author} {\bibfnamefont {R.}~\bibnamefont
  {Liu}}, \bibinfo {author} {\bibfnamefont {J.}~\bibnamefont {Yi}},\ and\
  \bibinfo {author} {\bibfnamefont {D.~V.}\ \bibnamefont {Else}},\ }\href@noop
  {} {\bibinfo {title} {A local description of strong symmetries and
  strong-to-weak symmetry breaking in quantum many-body systems}} (\bibinfo
  {year} {2026}),\ \Eprint {https://arxiv.org/abs/2605.28925}
  {arXiv:2605.28925} \BibitemShut {NoStop}%
\bibitem [{\citenamefont {Liu}\ and\ \citenamefont
  {Ho}(2026)}]{LiuHo2026Metrology}%
  \BibitemOpen
  \bibfield  {author} {\bibinfo {author} {\bibfnamefont {C.}~\bibnamefont
  {Liu}}\ and\ \bibinfo {author} {\bibfnamefont {W.~W.}\ \bibnamefont {Ho}},\
  }\href@noop {} {\bibinfo {title} {Metrological characterization of
  strong-to-weak spontaneous symmetry breaking}} (\bibinfo {year} {2026}),\
  \Eprint {https://arxiv.org/abs/2612.26716} {arXiv:2612.26716} \BibitemShut
  {NoStop}%
\bibitem [{\citenamefont {Wei}\ \emph {et~al.}(2026)\citenamefont {Wei},
  \citenamefont {Fechisin}, \citenamefont {Wang}, \citenamefont {Shah},
  \citenamefont {Lu}, \citenamefont {Lin},\ and\ \citenamefont
  {Gorshkov}}]{Wei2026Processor}%
  \BibitemOpen
  \bibfield  {author} {\bibinfo {author} {\bibfnamefont {Z.-Y.}\ \bibnamefont
  {Wei}}, \bibinfo {author} {\bibfnamefont {C.}~\bibnamefont {Fechisin}},
  \bibinfo {author} {\bibfnamefont {Y.-X.}\ \bibnamefont {Wang}}, \bibinfo
  {author} {\bibfnamefont {J.}~\bibnamefont {Shah}}, \bibinfo {author}
  {\bibfnamefont {T.-C.}\ \bibnamefont {Lu}}, \bibinfo {author} {\bibfnamefont
  {C.-J.}\ \bibnamefont {Lin}},\ and\ \bibinfo {author} {\bibfnamefont {A.~V.}\
  \bibnamefont {Gorshkov}},\ }\href@noop {} {\bibinfo {title} {Strong-to-weak
  spontaneous symmetry breaking transitions on a quantum processor}} (\bibinfo
  {year} {2026}),\ \Eprint {https://arxiv.org/abs/2610.26229}
  {arXiv:2610.26229} \BibitemShut {NoStop}%
\bibitem [{\citenamefont {Hohenberg}(1967)}]{Hohenberg1967}%
  \BibitemOpen
  \bibfield  {author} {\bibinfo {author} {\bibfnamefont {P.~C.}\ \bibnamefont
  {Hohenberg}},\ }\bibfield  {title} {\bibinfo {title} {Existence of long-range
  order in one and two dimensions},\ }\href
  {https://doi.org/10.1103/PhysRev.158.383} {\bibfield  {journal} {\bibinfo
  {journal} {Phys. Rev.}\ }\textbf {\bibinfo {volume} {158}},\ \bibinfo {pages}
  {383} (\bibinfo {year} {1967})}\BibitemShut {NoStop}%
\bibitem [{\citenamefont {Bufetov}\ \emph {et~al.}(2018)\citenamefont
  {Bufetov}, \citenamefont {Dabrowski},\ and\ \citenamefont {Qiu}}]{BDQ2018}%
  \BibitemOpen
  \bibfield  {author} {\bibinfo {author} {\bibfnamefont {A.~I.}\ \bibnamefont
  {Bufetov}}, \bibinfo {author} {\bibfnamefont {Y.}~\bibnamefont {Dabrowski}},\
  and\ \bibinfo {author} {\bibfnamefont {Y.}~\bibnamefont {Qiu}},\ }\bibfield
  {title} {\bibinfo {title} {Linear rigidity of stationary stochastic
  processes},\ }\href {https://doi.org/10.1017/etds.2016.140} {\bibfield
  {journal} {\bibinfo  {journal} {Ergod. Theory Dyn. Syst.}\ }\textbf {\bibinfo
  {volume} {38}},\ \bibinfo {pages} {2493} (\bibinfo {year}
  {2018})}\BibitemShut {NoStop}%
\bibitem [{\citenamefont {Rachel}\ \emph {et~al.}(2012)\citenamefont {Rachel},
  \citenamefont {Laflorencie}, \citenamefont {Song},\ and\ \citenamefont
  {Le~Hur}}]{HurPRL2012}%
  \BibitemOpen
  \bibfield  {author} {\bibinfo {author} {\bibfnamefont {S.}~\bibnamefont
  {Rachel}}, \bibinfo {author} {\bibfnamefont {N.}~\bibnamefont {Laflorencie}},
  \bibinfo {author} {\bibfnamefont {H.~F.}\ \bibnamefont {Song}},\ and\
  \bibinfo {author} {\bibfnamefont {K.}~\bibnamefont {Le~Hur}},\ }\bibfield
  {title} {\bibinfo {title} {Detecting quantum critical points using bipartite
  fluctuations},\ }\href {https://doi.org/10.1103/PhysRevLett.108.116401}
  {\bibfield  {journal} {\bibinfo  {journal} {Phys. Rev. Lett.}\ }\textbf
  {\bibinfo {volume} {108}},\ \bibinfo {pages} {116401} (\bibinfo {year}
  {2012})}\BibitemShut {NoStop}%
\bibitem [{\citenamefont {Song}\ \emph {et~al.}(2010)\citenamefont {Song},
  \citenamefont {Rachel},\ and\ \citenamefont {Le~Hur}}]{HurPRB2010}%
  \BibitemOpen
  \bibfield  {author} {\bibinfo {author} {\bibfnamefont {H.~F.}\ \bibnamefont
  {Song}}, \bibinfo {author} {\bibfnamefont {S.}~\bibnamefont {Rachel}},\ and\
  \bibinfo {author} {\bibfnamefont {K.}~\bibnamefont {Le~Hur}},\ }\bibfield
  {title} {\bibinfo {title} {General relation between entanglement and
  fluctuations in one dimension},\ }\href
  {https://doi.org/10.1103/PhysRevB.82.012405} {\bibfield  {journal} {\bibinfo
  {journal} {Phys. Rev. B}\ }\textbf {\bibinfo {volume} {82}},\ \bibinfo
  {pages} {012405} (\bibinfo {year} {2010})}\BibitemShut {NoStop}%
\bibitem [{\citenamefont {Goldstein}\ and\ \citenamefont
  {Sela}(2018)}]{GoldsteinSela2018}%
  \BibitemOpen
  \bibfield  {author} {\bibinfo {author} {\bibfnamefont {M.}~\bibnamefont
  {Goldstein}}\ and\ \bibinfo {author} {\bibfnamefont {E.}~\bibnamefont
  {Sela}},\ }\bibfield  {title} {\bibinfo {title} {Symmetry-resolved
  entanglement in many-body systems},\ }\href
  {https://doi.org/10.1103/PhysRevLett.120.200602} {\bibfield  {journal}
  {\bibinfo  {journal} {Phys. Rev. Lett.}\ }\textbf {\bibinfo {volume} {120}},\
  \bibinfo {pages} {200602} (\bibinfo {year} {2018})}\BibitemShut {NoStop}%
\bibitem [{\citenamefont {Estienne}\ \emph {et~al.}(2022)\citenamefont
  {Estienne}, \citenamefont {St{\'e}phan},\ and\ \citenamefont
  {Witczak-Krempa}}]{WilliamNC2022}%
  \BibitemOpen
  \bibfield  {author} {\bibinfo {author} {\bibfnamefont {B.}~\bibnamefont
  {Estienne}}, \bibinfo {author} {\bibfnamefont {J.-M.}\ \bibnamefont
  {St{\'e}phan}},\ and\ \bibinfo {author} {\bibfnamefont {W.}~\bibnamefont
  {Witczak-Krempa}},\ }\bibfield  {title} {\bibinfo {title} {Cornering the
  universal shape of fluctuations},\ }\href
  {https://doi.org/10.1038/s41467-021-27727-1} {\bibfield  {journal} {\bibinfo
  {journal} {Nat. Commun.}\ }\textbf {\bibinfo {volume} {13}},\ \bibinfo
  {pages} {287} (\bibinfo {year} {2022})}\BibitemShut {NoStop}%
\bibitem [{\citenamefont {Voinea}\ \emph {et~al.}(2025)\citenamefont {Voinea},
  \citenamefont {Pu}, \citenamefont {Balram},\ and\ \citenamefont
  {Papi{\'c}}}]{Voinea2025CFL}%
  \BibitemOpen
  \bibfield  {author} {\bibinfo {author} {\bibfnamefont {C.}~\bibnamefont
  {Voinea}}, \bibinfo {author} {\bibfnamefont {S.}~\bibnamefont {Pu}}, \bibinfo
  {author} {\bibfnamefont {A.~C.}\ \bibnamefont {Balram}},\ and\ \bibinfo
  {author} {\bibfnamefont {Z.}~\bibnamefont {Papi{\'c}}},\ }\bibfield  {title}
  {\bibinfo {title} {Entanglement scaling and charge fluctuations in a {Fermi}
  liquid of composite fermions},\ }\href
  {https://doi.org/10.1103/PhysRevB.111.115119} {\bibfield  {journal} {\bibinfo
   {journal} {Phys. Rev. B}\ }\textbf {\bibinfo {volume} {111}},\ \bibinfo
  {pages} {115119} (\bibinfo {year} {2025})}\BibitemShut {NoStop}%
\bibitem [{\citenamefont {Tam}\ \emph {et~al.}(2024)\citenamefont {Tam},
  \citenamefont {Herzog-Arbeitman},\ and\ \citenamefont {Yu}}]{Tam2024Corner}%
  \BibitemOpen
  \bibfield  {author} {\bibinfo {author} {\bibfnamefont {P.~M.}\ \bibnamefont
  {Tam}}, \bibinfo {author} {\bibfnamefont {J.}~\bibnamefont
  {Herzog-Arbeitman}},\ and\ \bibinfo {author} {\bibfnamefont {J.}~\bibnamefont
  {Yu}},\ }\bibfield  {title} {\bibinfo {title} {Corner charge fluctuation as
  an observable for quantum geometry and entanglement in two-dimensional
  insulators},\ }\href {https://doi.org/10.1103/PhysRevLett.133.246603}
  {\bibfield  {journal} {\bibinfo  {journal} {Phys. Rev. Lett.}\ }\textbf
  {\bibinfo {volume} {133}},\ \bibinfo {pages} {246603} (\bibinfo {year}
  {2024})}\BibitemShut {NoStop}%
\bibitem [{\citenamefont {Torquato}(2018)}]{Salvatore2018PhysReport}%
  \BibitemOpen
  \bibfield  {author} {\bibinfo {author} {\bibfnamefont {S.}~\bibnamefont
  {Torquato}},\ }\bibfield  {title} {\bibinfo {title} {Hyperuniform states of
  matter},\ }\href {https://doi.org/10.1016/j.physrep.2018.03.001} {\bibfield
  {journal} {\bibinfo  {journal} {Phys. Rep.}\ }\textbf {\bibinfo {volume}
  {745}},\ \bibinfo {pages} {1} (\bibinfo {year} {2018})}\BibitemShut {NoStop}%
\bibitem [{\citenamefont {Jeon}\ and\ \citenamefont
  {Sakai}(2026)}]{JeonSakai2026}%
  \BibitemOpen
  \bibfield  {author} {\bibinfo {author} {\bibfnamefont {J.}~\bibnamefont
  {Jeon}}\ and\ \bibinfo {author} {\bibfnamefont {S.}~\bibnamefont {Sakai}},\
  }\bibfield  {title} {\bibinfo {title} {Quantum hyperuniformity and quantum
  weight},\ }\href {https://doi.org/10.1103/kpy1-ypx4} {\bibfield  {journal}
  {\bibinfo  {journal} {Phys. Rev. B}\ }\textbf {\bibinfo {volume} {113}},\
  \bibinfo {pages} {L241113} (\bibinfo {year} {2026})}\BibitemShut {NoStop}%
\bibitem [{\citenamefont {Han}\ and\ \citenamefont
  {Hartnoll}(2018)}]{HanHartnoll2018}%
  \BibitemOpen
  \bibfield  {author} {\bibinfo {author} {\bibfnamefont {X.}~\bibnamefont
  {Han}}\ and\ \bibinfo {author} {\bibfnamefont {S.~A.}\ \bibnamefont
  {Hartnoll}},\ }\bibfield  {title} {\bibinfo {title} {Locality bound for
  dissipative quantum transport},\ }\href
  {https://doi.org/10.1103/PhysRevLett.121.170601} {\bibfield  {journal}
  {\bibinfo  {journal} {Phys. Rev. Lett.}\ }\textbf {\bibinfo {volume} {121}},\
  \bibinfo {pages} {170601} (\bibinfo {year} {2018})}\BibitemShut {NoStop}%
\bibitem [{\citenamefont {Caspar}\ \emph {et~al.}(2016)\citenamefont {Caspar},
  \citenamefont {Hebenstreit}, \citenamefont {Mesterh{\'a}zy},\ and\
  \citenamefont {Wiese}}]{Caspar2016}%
  \BibitemOpen
  \bibfield  {author} {\bibinfo {author} {\bibfnamefont {S.}~\bibnamefont
  {Caspar}}, \bibinfo {author} {\bibfnamefont {F.}~\bibnamefont {Hebenstreit}},
  \bibinfo {author} {\bibfnamefont {D.}~\bibnamefont {Mesterh{\'a}zy}},\ and\
  \bibinfo {author} {\bibfnamefont {U.-J.}\ \bibnamefont {Wiese}},\ }\bibfield
  {title} {\bibinfo {title} {Dynamics of dissipative {Bose-Einstein}
  condensation},\ }\href {https://doi.org/10.1103/PhysRevA.93.021602}
  {\bibfield  {journal} {\bibinfo  {journal} {Phys. Rev. A}\ }\textbf {\bibinfo
  {volume} {93}},\ \bibinfo {pages} {021602} (\bibinfo {year}
  {2016})}\BibitemShut {NoStop}%
\bibitem [{\citenamefont {Wan}\ and\ \citenamefont {Jian}(2026)}]{WanJian2026}%
  \BibitemOpen
  \bibfield  {author} {\bibinfo {author} {\bibfnamefont {Z.-Q.}\ \bibnamefont
  {Wan}}\ and\ \bibinfo {author} {\bibfnamefont {S.-K.}\ \bibnamefont {Jian}},\
  }\href@noop {} {\bibinfo {title} {Absence of fermionic strong-to-weak
  symmetry breaking under finite dephasing}} (\bibinfo {year} {2026}),\ \Eprint
  {https://arxiv.org/abs/2612.27382} {arXiv:2612.27382} \BibitemShut {NoStop}%
\bibitem [{\citenamefont {Hartke}\ \emph {et~al.}(2020)\citenamefont {Hartke},
  \citenamefont {Oreg}, \citenamefont {Jia},\ and\ \citenamefont
  {Zwierlein}}]{Hartke2020}%
  \BibitemOpen
  \bibfield  {author} {\bibinfo {author} {\bibfnamefont {T.}~\bibnamefont
  {Hartke}}, \bibinfo {author} {\bibfnamefont {B.}~\bibnamefont {Oreg}},
  \bibinfo {author} {\bibfnamefont {N.}~\bibnamefont {Jia}},\ and\ \bibinfo
  {author} {\bibfnamefont {M.}~\bibnamefont {Zwierlein}},\ }\bibfield  {title}
  {\bibinfo {title} {Doublon-hole correlations and fluctuation thermometry in a
  {Fermi-Hubbard} gas},\ }\href
  {https://doi.org/10.1103/PhysRevLett.125.113601} {\bibfield  {journal}
  {\bibinfo  {journal} {Phys. Rev. Lett.}\ }\textbf {\bibinfo {volume} {125}},\
  \bibinfo {pages} {113601} (\bibinfo {year} {2020})}\BibitemShut {NoStop}%
\bibitem [{\citenamefont {Hung}\ \emph {et~al.}(2011)\citenamefont {Hung},
  \citenamefont {Zhang}, \citenamefont {Ha}, \citenamefont {Tung},
  \citenamefont {Gemelke},\ and\ \citenamefont {Chin}}]{Hung2011Density}%
  \BibitemOpen
  \bibfield  {author} {\bibinfo {author} {\bibfnamefont {C.-L.}\ \bibnamefont
  {Hung}}, \bibinfo {author} {\bibfnamefont {X.}~\bibnamefont {Zhang}},
  \bibinfo {author} {\bibfnamefont {L.-C.}\ \bibnamefont {Ha}}, \bibinfo
  {author} {\bibfnamefont {S.-K.}\ \bibnamefont {Tung}}, \bibinfo {author}
  {\bibfnamefont {N.}~\bibnamefont {Gemelke}},\ and\ \bibinfo {author}
  {\bibfnamefont {C.}~\bibnamefont {Chin}},\ }\bibfield  {title} {\bibinfo
  {title} {Extracting density-density correlations from in situ images of
  atomic quantum gases},\ }\href
  {https://doi.org/10.1088/1367-2630/13/7/075019} {\bibfield  {journal}
  {\bibinfo  {journal} {New J. Phys.}\ }\textbf {\bibinfo {volume} {13}},\
  \bibinfo {pages} {075019} (\bibinfo {year} {2011})}\BibitemShut {NoStop}%
\bibitem [{\citenamefont {Stahl}\ \emph {et~al.}(2022)\citenamefont {Stahl},
  \citenamefont {Lake},\ and\ \citenamefont {Nandkishore}}]{StahlLake2022}%
  \BibitemOpen
  \bibfield  {author} {\bibinfo {author} {\bibfnamefont {C.}~\bibnamefont
  {Stahl}}, \bibinfo {author} {\bibfnamefont {E.}~\bibnamefont {Lake}},\ and\
  \bibinfo {author} {\bibfnamefont {R.}~\bibnamefont {Nandkishore}},\
  }\bibfield  {title} {\bibinfo {title} {Spontaneous breaking of multipole
  symmetries},\ }\href {https://doi.org/10.1103/PhysRevB.105.155107} {\bibfield
   {journal} {\bibinfo  {journal} {Phys. Rev. B}\ }\textbf {\bibinfo {volume}
  {105}},\ \bibinfo {pages} {155107} (\bibinfo {year} {2022})}\BibitemShut
  {NoStop}%
\bibitem [{\citenamefont {Huang}\ \emph {et~al.}(2021)\citenamefont {Huang},
  \citenamefont {Hu}, \citenamefont {Yang}, \citenamefont {Liu},\ and\
  \citenamefont {Zhang}}]{Huang2021Algae}%
  \BibitemOpen
  \bibfield  {author} {\bibinfo {author} {\bibfnamefont {M.}~\bibnamefont
  {Huang}}, \bibinfo {author} {\bibfnamefont {W.}~\bibnamefont {Hu}}, \bibinfo
  {author} {\bibfnamefont {S.}~\bibnamefont {Yang}}, \bibinfo {author}
  {\bibfnamefont {Q.-X.}\ \bibnamefont {Liu}},\ and\ \bibinfo {author}
  {\bibfnamefont {H.~P.}\ \bibnamefont {Zhang}},\ }\bibfield  {title} {\bibinfo
  {title} {Circular swimming motility and disordered hyperuniform state in an
  algae system},\ }\href {https://doi.org/10.1073/pnas.2100493118} {\bibfield
  {journal} {\bibinfo  {journal} {Proc. Natl. Acad. Sci. U.S.A.}\ }\textbf
  {\bibinfo {volume} {118}},\ \bibinfo {pages} {e2100493118} (\bibinfo {year}
  {2021})}\BibitemShut {NoStop}%
\bibitem [{\citenamefont {Torquato}\ and\ \citenamefont
  {Stillinger}(2003)}]{TS2003}%
  \BibitemOpen
  \bibfield  {author} {\bibinfo {author} {\bibfnamefont {S.}~\bibnamefont
  {Torquato}}\ and\ \bibinfo {author} {\bibfnamefont {F.~H.}\ \bibnamefont
  {Stillinger}},\ }\bibfield  {title} {\bibinfo {title} {Local density
  fluctuations, hyperuniformity, and order metrics},\ }\href
  {https://doi.org/10.1103/PhysRevE.68.041113} {\bibfield  {journal} {\bibinfo
  {journal} {Phys. Rev. E}\ }\textbf {\bibinfo {volume} {68}},\ \bibinfo
  {pages} {041113} (\bibinfo {year} {2003})}\BibitemShut {NoStop}%
\bibitem [{\citenamefont {De~Luca}\ \emph {et~al.}(2024)\citenamefont
  {De~Luca}, \citenamefont {Ma}, \citenamefont {Nardini},\ and\ \citenamefont
  {Cates}}]{DeLuca2024}%
  \BibitemOpen
  \bibfield  {author} {\bibinfo {author} {\bibfnamefont {F.}~\bibnamefont
  {De~Luca}}, \bibinfo {author} {\bibfnamefont {X.}~\bibnamefont {Ma}},
  \bibinfo {author} {\bibfnamefont {C.}~\bibnamefont {Nardini}},\ and\ \bibinfo
  {author} {\bibfnamefont {M.~E.}\ \bibnamefont {Cates}},\ }\bibfield  {title}
  {\bibinfo {title} {Hyperuniformity in phase ordering: the roles of activity,
  noise, and non-constant mobility},\ }\href
  {https://doi.org/10.1088/1361-648X/ad5b45} {\bibfield  {journal} {\bibinfo
  {journal} {J. Phys.: Condens. Matter}\ }\textbf {\bibinfo {volume} {36}},\
  \bibinfo {pages} {405101} (\bibinfo {year} {2024})}\BibitemShut {NoStop}%
\bibitem [{\citenamefont {Jin}\ \emph {et~al.}(2022)\citenamefont {Jin},
  \citenamefont {Ferreira}, \citenamefont {Filippone},\ and\ \citenamefont
  {Giamarchi}}]{Jin2022Resistors}%
  \BibitemOpen
  \bibfield  {author} {\bibinfo {author} {\bibfnamefont {T.}~\bibnamefont
  {Jin}}, \bibinfo {author} {\bibfnamefont {J.~S.}\ \bibnamefont {Ferreira}},
  \bibinfo {author} {\bibfnamefont {M.}~\bibnamefont {Filippone}},\ and\
  \bibinfo {author} {\bibfnamefont {T.}~\bibnamefont {Giamarchi}},\ }\bibfield
  {title} {\bibinfo {title} {Exact description of quantum stochastic models as
  quantum resistors},\ }\href
  {https://doi.org/10.1103/PhysRevResearch.4.013109} {\bibfield  {journal}
  {\bibinfo  {journal} {Phys. Rev. Res.}\ }\textbf {\bibinfo {volume} {4}},\
  \bibinfo {pages} {013109} (\bibinfo {year} {2022})}\BibitemShut {NoStop}%
\bibitem [{\citenamefont {Jara}(2009)}]{Jara2009}%
  \BibitemOpen
  \bibfield  {author} {\bibinfo {author} {\bibfnamefont {M.}~\bibnamefont
  {Jara}},\ }\href@noop {} {\bibinfo {title} {Hydrodynamic limit of particle
  systems with long jumps}} (\bibinfo {year} {2009}),\ \Eprint
  {https://arxiv.org/abs/0805.1326} {arXiv:0805.1326} \BibitemShut {NoStop}%
\end{thebibliography}%
\end{document}